\documentclass[11pt]{article}

\usepackage[a4paper,margin=28mm]{geometry}
\usepackage{amsmath,amssymb,amsthm,mathtools}
\usepackage{booktabs}
\usepackage{float}
\usepackage{microtype}
\usepackage[hidelinks]{hyperref}
\usepackage{xcolor}
\numberwithin{equation}{section}
\allowdisplaybreaks[2]

\theoremstyle{definition}
\newtheorem{theorem}{Theorem}[section]
\newtheorem{lemma}[theorem]{Lemma}
\newtheorem{proposition}[theorem]{Proposition}
\newtheorem{corollary}[theorem]{Corollary}
\newtheorem{example}[theorem]{Example}
\newtheorem{remark}[theorem]{Remark}
\newtheorem{definition}[theorem]{Definition}
\newcommand{\F}{\mathbb F}
\newcommand{\Tr}{\operatorname{Tr}}
\newcommand{\C}{\mathcal C}
\newcommand{\wt}{\operatorname{wt}}
\newcommand{\bc}{\boldsymbol c}

\title{Minimal Binary Linear Codes from Two-to-One Functions and  Related Optimal Locally Repairable Codes}
\author{Gehui Rui\thanks{Gehui Rui is with the School of Cyberspace Security, Hangzhou Dianzi University, Hangzhou 310018, China (e-mail: 18555152912@163.com).}
\and
Liqin Qian\thanks{Corresponding author. Liqin Qian is with the School of Cyberspace Security, Hangzhou Dianzi University, Hangzhou 310018, China, and also with the Zhejiang Provincial Key Laboratory for Sensitive Data Security Protection and Confidentiality Management, Hangzhou 310018, China (e-mail: qianliqin\_1108@163.com). This work was supported in part by the National Natural Science Foundation of China under Grant 12301663, in part by the Fundamental Research Funds for the Provincial Universities of Zhejiang under Grant GK269910299001-025, and in part by the Zhejiang Provincial Key Laboratory for Sensitive Data Security Protection and Confidentiality Management under Grant 2024E10048.}}

\date{}

\begin{document}
\maketitle

\begin{abstract}
Two-to-one functions have found fruitful applications in coding theory and cryptography. In particular, they have been widely employed to construct linear codes via various approaches. The objective of this paper is to construct binary linear codes with few weights via the defining-set approach, where the defining sets are determined by known two-to-one functions together with certain additional restrictions, and the resulting code is a binary SR-sum built from two distinct defining sets. We also
completely determine their weight distributions. The linear codes presented in this paper, except for those given by Theorem \ref{lem:family-II-factors}, differ in parameters from those known in the literature, and some of them are even optimal or almost optimal according to the online Database of Grassl.
%The linear codes presented in this paper differ in parameters from those known in the literature (except for the codes given by Theorem \ref{lem:family-II-factors}). Besides, some of the constructed binary linear codes are optimal or almost optimal according to the online Database of Grassl.
%We next observe that the derived binary linear codes also have the minimality property for most cases.
Notably, we prove that our codes are projective, and minimal without imposing any additional conditions.
%Besides, the constructed binary linear codes are shown to be projective, and their minimality is established under the respective parameter conditions via the Ashikhmin-Barg criterion.
We further investigate the local repairability of the Cartesian-product trace codes. Every constructed code of length $N$ has all-symbol locality $3$ and all-symbol $(3,\sqrt{N}-1)$-availability, that is, each coordinate admits at least $\sqrt{N}-1$ pairwise disjoint recovery sets of size $3$; for the two families over $\mathbb{F}_{2^{2m+1}}$ and $\mathbb{F}_{2^{km}}$, the all-symbol locality is further reduced to $2$ whenever $\binom{2}{n}=1$. Finally, by puncturing the constructed codes onto suitable subblocks and taking duals, we obtain explicit trace-code realizations of the Singleton-optimal $[4s,\,3s-2,\,4]$ binary LRC family with all-symbol locality $3$ classified by Hao et al.
%Numerical examples show that some constituent codes attain the best known minimum distances.
\end{abstract}


\section{Introduction}
\label{sec:introduction}

Binary linear codes are widely used in computer and communication
systems, data storage devices, and consumer electronics
\cite{CostelloHagenauerImaiWicker1998}.
In particular, binary linear codes with few nonzero weights have attracted much
attention due to their applications in secret sharing
\cite{CarletDing2005,DingDing2015,MesnagerQianCaoYuan2023,MesnagerSinak2020}, strongly regular graphs
\cite{CalderbankKantor1986}, association schemes
\cite{CalderbankGoethals1984}, authentication codes
\cite{DingWang2005} and some other fields. In particular, one-weight codes are closely connected to the theory of Steiner systems and designs \cite{Ding2018}. Accordingly, the construction of few-weight binary linear codes with explicitly determined weight distributions has become an important and active research topic in coding theory. For further details on such codes, see, e.g.,
\cite{Ding2016Boolean,GologluKrasnayova2019,HengWangWang2021,LiLiHellesethQu2021,MesnagerQianCao2023FurtherProjective,MesnagerQianCaoYuan2023,TangCarletZhou2017,WangZhengZhang2021}.

A standard approach to constructing linear codes with good properties is the defining set method, which was first proposed by Ding and Niederreiter by \cite{DingN2007}.
%A well-known generic construction of linear codes is based on defining sets.
Let $n$ be a positive integer and $\mathbb{F}_{2^n}$ denote the finite field
of order $2^n$. For a set $D \subseteq \mathbb{F}_{2^n}$, define
\begin{equation}\label{Cd}
  \C_D=\left\{
    \bigl(\Tr_n(ad)\bigr)_{d\in D}:a\in\F_{2^n}
  \right\},
\end{equation}
where $\operatorname{Tr}_n$ denotes the trace function from
$\mathbb{F}_{2^n}$ to $\mathbb{F}_2$. The resulting $\mathcal{C}_D$ is a binary linear
code of length $|D|$ with dimension at most $n$, and $D$ is called the
defining set of $\mathcal{C}_D$. The key challenge is therefore to choose the defining set $D$ such that the resulting code has only a few nonzero weights, while its parameters and weight distribution can be determined explicitly. Ding \cite{Ding2016Boolean} reviewed recent developments and proposed several open problems to encourage further investigation into binary linear codes derived from Boolean functions. Then G{\"o}lo{\u g}lu and Krasnayov{\'a} \cite{GologluKrasnayova2019} established rigorous proofs of four of these conjectures, resolving the corresponding open questions. Based on the  defining set construction, Ding \cite{Ding2020} set up a connection
between the weight distributions of projective binary linear codes and the Walsh spectra of Boolean functions. Along this line, numerous new families of few-weight linear codes have been constructed by using the supports or images of suitably chosen functions over finite fields as their defining sets \cite{DingHengZhou2018,HengWangWang2021,LiLiHellesethQu2021,LiMesnager2020Survey,LiLiZhang2026,MesnagerQianCao2023FurtherProjective,MesnagerQianCaoYuan2023,MesnagerSinak2020,WangZhengZhang2021}. These developments highlight the crucial role of Boolean functions in constructing linear codes with optimal or desirable parameters and in explicitly determining their parameters and weight distributions.

In recent years, two-to-one (2-to-1) functions over finite fields have attracted considerable research attention \cite{LiMesnagerQu2021, LiLiZhang2026, MesnagerQu2019,  YuanZhengWang2021}, and have also been shown to be effective tools for constructing linear codes with optimal parameters \cite{LiLiHellesethQu2021,LiLiZhang2026,MesnagerQianCao2023FurtherProjective,MesnagerQianCaoYuan2023}.
%It was observed [36] that two-to-one (or 2-to-1) mappings over finite fields also play an important role in constructing linear codes.
In particular, Li et al. \cite{LiLiHellesethQu2021} and Mesnager et al. \cite{MesnagerQianCao2023FurtherProjective,MesnagerQianCaoYuan2023} employed the known 2-to-1 functions $F(x)$ to construct several new classes of binary few-weight linear codes of the form (\ref{Cd})  by taking $D=\{F(x), x\in \F_{2^n}\}\backslash \{0\}$ as the defining set. Mesnager et al. \cite{MesnagerQianCao2023FurtherProjective,MesnagerQianCaoYuan2023}  further investigated the minimality of these codes and described the access structures of the secret sharing schemes based on their dual codes. Consequently, minimal linear codes have important applications in secret sharing schemes \cite{DingDing2015,MesnagerO,MesnagerSinak2020}, which are methods for distributing a secret among a group of participants, each of whom is allocated a share of
the secret. It is worth mentioning that they have also been employed to develop a new protocol for secure two-party computation \cite{CCP}, in which they play a crucial role in ensuring privacy. These applications have motivated extensive research on the construction of minimal linear codes using suitably chosen defining sets or functions over finite fields (see, e.g., \cite{DingDing2015,DingHengZhou2018,MesnagerQianCaoYuan2023,MesnagerSinak2020} and the references
therein).

Locally repairable codes (LRCs) have attracted
considerable research attention due to their applications in
distributed storage systems \cite{GopalanHuangSimitciYekhanin2012,HuangYaakobiUchikawaSiegel2016,LuoCao2021}.
An LRC allows an erased code symbol to be recovered by accessing only a
small number of other symbols. Gopalan et al. \cite{GopalanHuangSimitciYekhanin2012} formalized this
locality notion and established the Singleton-like bound relating the
minimum distance, dimension, and locality. Rawat et al. \cite{RawatPapailiopoulosDimakisVishwanath2016} further
introduced availability, which requires multiple pairwise disjoint
recovery sets and thereby enables parallel recovery alternatives.
Constructions with high availability were subsequently investigated by
Silberstein and Zeh \cite{SilbersteinZeh2018}. Binary LRCs are particularly attractive
because of their implementation advantages, and their bounds and
constructions have been extensively studied \cite{CadambeMazumdar2015, HaoXia, HuangYaakobiUchikawaSiegel2016, LuoCao2021}. In particular, Luo and Cao \cite{LuoCao2021} presented general
constructions of optimal binary locally recoverable codes, while Hao
et al. \cite{HaoXia} developed a parity-check matrix approach and completely
enumerated optimal binary LRCs attaining the Singleton-like bound, up
to equivalence of linear codes. These developments motivate the study
of explicit algebraic constructions that combine small locality and
high availability with transparent coordinate and recovery structures.
The Cartesian-product trace codes considered in this paper provide a
natural framework for such an investigation.

%{\color{red}In distributed storage systems, locally repairable codes (LRCs) are a class
%of codes in which a failed node can be repaired by accessing at most
%$r$ other nodes, where $r$ is a predetermined value.
%For a length-$N$ code with dimension $K$, the code is said to have all-symbol locality $r$ if every symbol is recoverable from
%a set of at most $r$ other symbols~\cite{HuangYaakobiUchikawaSiegel2016}.
%In addition to symbol locality, another important property of LRCs
%is their symbol availability, meaning the number of pairwise
%disjoint recovery sets that can be used to recover a given symbol,
%each containing at most $r$ other symbols.
%High availability is a particularly attractive property for
%so-called hot data in a distributed storage
%network \cite{HuangYaakobiUchikawaSiegel2016,RawatPapailiopoulosDimakisVishwanath2016}.}

This paper focuses on further investigating the construction of new binary linear codes with few nonzero weights from known two-to-one functions by using defining sets, and studying the minimality
and local repairability of the resulting codes. We have two main motivations for this study. Our \textbf{first motivation} stems from the observation that one of the most effective approaches to constructing new minimal binary linear codes is through appropriate defining sets related to the two-to-one functions \cite{LiLiHellesethQu2021, MesnagerQianCao2023FurtherProjective,MesnagerQianCaoYuan2023}. In \cite{LiLiHellesethQu2021}, the second construction considered by the authors is of the form (\ref{Cd}) by taking the defining set $D_F=\{F(x): x\in \F_{2^n}\}\backslash \{0\}$. Furthermore, Mesnager  et al. \cite{MesnagerQianCao2023FurtherProjective} constructed the binary
linear code $\mathcal{C}_{D_F}$ in (\ref{Cd}) with the defining set
$D_F = \left\{ F(x) \colon \operatorname{Tr}_{n}(F(x)) = v,\ x \in \mathbb{F}_{2^n} \right\} \setminus \{0\}$, where $v\in \F_2.$ Subsequently, Mesnager et al. \cite{MesnagerQianCaoYuan2023} considered an extension of the construction (\ref{Cd}), and proposed another construction of linear codes, described as follows:
\begin{equation}
\label{eq:C-tilde-DF}
{\mathcal{C}}_{D_F}
=\Bigl\{{\boldsymbol{c}}_{a,b}
=\bigl(\operatorname{Tr}_{n}(ad_i+bd_j)\bigr)_{(d_i,d_j)\in D_F^{2}}
:\ a,b\in\mathbb{F}_{2^{n}}\Bigr\},
\end{equation}where $D_F=\{F(x): x\in \F_{2^n}\}\backslash \{0\}.$
This naturally leads to the following problem:\vspace*{0.3cm}\\
\textbf{Problem 1:} Following the construction of (\ref{eq:C-tilde-DF}), is it possible to construct new binary linear codes via  two distinct defining sets associated with two-to-one functions, while imposing the trace condition $\Tr_n(\alpha y)=0$ on the nonzero elements of the images of two-to-one functions.
\vspace*{0.3cm}\\
The \textbf{second motivation} is derived from the observation that the Cartesian--product (see Subsection \ref{sec:product-trace-codes}) coordinate structure provides a natural framework for local recovery. Locally repairable codes allow an erased symbol to be recovered by accessing only a small number of other symbols \cite{GopalanHuangSimitciYekhanin2012}, while availability requires the existence of multiple pairwise disjoint recovery sets \cite{RawatPapailiopoulosDimakisVishwanath2016}. Explicit
constructions from defining sets and trace functions have proved useful in producing binary LRCs with prescribed locality and availability
\cite{LuoCao2021,SilbersteinZeh2018}. On the other hand, Hao et al.
classified a family of Singleton-optimal binary $[4s,3s-2,4]$ LRCs
with all-symbol locality $3$ \cite{HaoXia}. These developments
naturally lead to the following problem:

\medskip
\noindent\textbf{Problem 2:} For the codes constructed in Problem 1,
can additive decompositions of the defining sets be used to establish
all-symbol locality and explicit lower bounds on availability?
Moreover, can suitable coordinate sets be chosen so that the duals of
the resulting punctured codes attain the Singleton-like bound with
all-symbol locality $3$?

This paper addresses Problems 1 and 2.  Our main contributions are organized into the following three parts:
\begin{enumerate}
\item We construct six classes of binary linear codes with few weights (namely, 1-weight, 2-weight, 3-weight) from the construction (\ref{Cd})  by selecting the defining set associated with two-to-one functions, and completely determine their weight distributions (see Theorems \ref{lem:family-I-first-factor}, \ref{lem:family-I-second-factor}, \ref{lem:family-II-factors}, \ref{lem:family-iii-first-factor}, \ref{lem:family-iii-second-factors} and \ref{lem:famIV-constituents}).
Based on these six families of binary codes, we further construct four classes of few nonzero weights (precisely, 5-weight and 6-weight) binary linear codes  from Cartesian--product of two  trace-restricted defining sets associated with known two-to-one functions (see Theorems \ref{thm:family-I}, \ref{thm:family-II}, \ref{thm:family-iii} and \ref{thm:famIV-zero}).  It is worth noting that, for each of these families, we prove that the two defining sets are distinct (see Remarks \ref{re3.5}, \ref{re3.19}, and Propositions \ref{prop:family-II-images}, \ref{prop:famIV-distinct-sets}). Furthermore, all the binary linear codes constructed in Theorems  \ref{lem:family-I-second-factor}, \ref{thm:family-I}, \ref{lem:family-II-factors},  \ref{thm:family-II},  \ref{lem:family-iii-second-factors}, \ref{thm:family-iii}, \ref{lem:famIV-constituents} and \ref{thm:famIV-zero} are shown to be projective and minimal.

\item We establish local recovery relations yielding all-symbol
locality at most $3$ and all-symbol $(3,\ell-1)$-availability for
the Cartesian-product trace codes (see Proposition \ref{prop:lrc-rectangular-recovery} and Corollary  \ref{cor:availability}). We further characterize all-symbol locality exactly $2$ by the
conditions $D_i\subseteq D_i+D_i$, $i=1,2$, using weight-three
codewords of the dual codes (see Proposition  \ref{prop:lrc-exact-two}). Under the hypotheses
of Theorem \ref{thm:family-II} or Theorem \ref{thm:famIV-zero}, these conditions are shown to hold
when $\left(\frac{2}{n}\right)=1$, giving all-symbol locality $2$
(see Corollary \ref{cor:lrc-positive-sign}). For the $[1225,12,560]$ code, we also establish
all-symbol $(2,162)$-availability and exhibit explicit pairwise
disjoint recovery sets (see Example \ref{ex:lrc-1225}).

\item We determine the parameters of the punctured code
$\mathcal{C}_{E,F}$ and its dual when $E$ consists of linearly
independent elements and $F$ is a two-dimensional affine subspace.
In particular, $\mathcal{C}_{E,F}$ is a binary $[4s,s+2,4]$ code,
and its dual is a binary $[4s,3s-2,4]$ LRC with all-symbol locality
$3$ attaining the Singleton-like bound (see Proposition \ref{prop:lrc-puncture-dual}).
Moreover, for each code constructed in Theorems \ref{thm:family-I}, \ref{thm:family-II}, \ref{thm:family-iii} and \ref{thm:famIV-zero}, we prove that such
punctured codes exist  for every $2\leq s\leq n-1$ (see Corollary \ref{cor:lrc-puncture-four-families}).
%The relationship between the resulting parity-check matrices and the optimal LRC family classified by Hao et al. \cite{HaoXia} is clarified in Remark4.8, and
An explicit $[12,7,4]$ optimal LRC is given in Example \ref{ex:lrc-puncture-family-II}.
\end{enumerate}

The remainder of this paper is organized as follows.
Section~\ref{sec:prelim} introduces notation and the necessary preliminaries required for the subsequent sections. Section~\ref{sec:families} presents several families of new binary linear codes (except for the codes given by Theorem \ref{lem:family-II-factors}), determines their parameters and weight distributions, and establishes their minimality using the Ashikhmin--Barg condition.  Section~\ref{sec:lrc} investigates local recovery and availability, including exact all-symbol locality $2$ in certain cases, and shows that duals of suitably punctured codes provide explicit trace-code realizations of the optimal $[4s,3s-2,4]$ binary LRC family classified in \cite{HaoXia}, which attains the Singleton-like bound. Finally,
Section~\ref{sec:conclusion} summarizes the main results.

\section{Preliminaries}
\label{sec:prelim}

This section introduces the basic notation, definitions, and auxiliary
results used in the subsequent sections. For a finite set \(E\), let
\(|E|\) denote its cardinality and put \(E^*=E\setminus\{0\}\).
%Unless otherwise stated, all vector-space dimensions are taken over \(\F_2\).

Let \(m\) and \(n\) be positive integers with \(m\mid n\). The \textit{relative trace}
from \(\F_{2^n}\) to \(\F_{2^m}\) is defined by
\[
  \Tr_m^n(x)
  =x+x^{2^m}+\cdots
   +x^{2^{\left(\frac nm-1\right)m}}.
\]
In particular, the \textit{absolute trace} from \(\F_{2^n}\) to \(\F_2\) is
denoted by
\[
  \Tr_n(x)=x+x^2+\cdots+x^{2^{n-1}}.
\]

For an \(\F_2\)-subspace
\(U\subseteq\F_{2^n}\), its \emph{orthogonal complement} is defined as
\[
  U^\perp
  =\{a\in\F_{2^n}:\Tr_n(au)=0\text{ for all }u\in U\}.
\]
Then \(\dim U+\dim U^\perp=n\).

For convenience, for any fixed  \(\alpha\in\F_{2^n}^*\), we denote
\begin{equation}
  H_\alpha=\{y\in\F_{2^n}:\Tr_n(\alpha y)=0\}.
  \label{eq:trace-hyperplane}
\end{equation}

\subsection{Two-to-one functions}

A mapping \(F\colon\F_{2^n}\to\F_{2^n}\) is called two-to-one, or
\(2\)-to-\(1\), if
\[
  |F^{-1}(a)|\in\{0,2\},\qquad \forall a\in\F_{2^n}.
\]
If \(F(x)\) is a \textit{two-to-one function} over \(\F_{2^n}\), then
\(F(x)+c\) is also a two-to-one function over \(\F_{2^n}\) for every
\(c\in\F_{2^n}\); in particular, \(F(x)+F(0)\) is two-to-one and
vanishes at \(x=0\).

In what follows, we recall some known two-to-one functions over
$\mathbb{F}_{2^n}$ that will be used in Section~\ref{sec:families} to construct
binary linear codes.

\begin{lemma}[{\cite{YuanZhengWang2021}}]
\label{lem:two-to-one-quadratic}
Let \(m\) and \(i\) be positive integers with \(\gcd(m,i)=1\) and
\(n=2m\). Suppose that \(\delta\in\F_{2^n}\) and \(c\in\F_{2^m}^*\) satisfy
\(\Tr_m^n\!\left(\delta^2+c^{2^{m-i}}\delta\right)\ne0\). Then
\[
  F(x)=(x^{2^m}+x+\delta)^{2^i+1}+cx
\]
is \(2\)-to-\(1\) over \(\F_{2^n}\).
\end{lemma}

\begin{lemma}[{\cite{YuanZhengWang2021}}]
\label{lem:two-to-one-quadratic-delta}
Let \(n=2m\) and \(\delta\in\F_{2^n}\), where \(m\) is even and
\(\Tr_n(\delta)=1\). Then
\[
  F(x)=(x^2+x+\delta)^{2^m+1}+x
\]
is \(2\)-to-\(1\) over \(\F_{2^n}\).
\end{lemma}

\begin{lemma}[{\cite{LiMesnagerQu2021}}]
\label{lem:two-to-one-odd}
Let \(n=2m+1\), where \(m\) is a positive integer. Then
\[
  F(x)=x^{2^{m+1}+2}+x^{2^{m+1}}+x^2+x
\]
is \(2\)-to-\(1\) over \(\F_{2^n}\).
\end{lemma}
The following lemma from \cite[Theorem~3]{CharpinKyureghyanSuder2014}
by taking $s=\gamma=1$, $i=r$, $j=0$, and $t=2^r+1$,
since $n$ is odd and $\operatorname{Tr}_n(1)=1$.\begin{lemma}[{\cite{CharpinKyureghyanSuder2014}}]
\label{lem:two-to-one-trace-odd}
Let \(n=2m+1\), where \(m\) is a positive integer. For
\(1\leq r\leq n-1\), the function
\[
  F(x)=x+\Tr_n(x^{2^r+1})
\]
is \(2\)-to-\(1\) over \(\F_{2^n}\).
\end{lemma}

\begin{lemma}[{\cite{LiMesnagerQu2021}}]
\label{lem:two-to-one-cubic}
Let \(n=3m\), where \(m\) is a positive integer satisfying
\(m\not\equiv1\pmod3\). Then
\[
  F(x)=x^{2^{2m}+1}+x^{2^{m+1}}+x^{2^m+1}+x
\]
is \(2\)-to-\(1\) over \(\F_{2^n}\).
\end{lemma}

\begin{lemma}[{\cite{LiLiZhang2026}}]
\label{lem:two-to-one-cubic-trace}
Let \(n=3m\), where \(m\) is a positive integer. For
\(c\in\F_{2^m}\setminus\{0,1\}\), the following functions are
\(2\)-to-\(1\) over \(\F_{2^n}\):
\begin{enumerate}
  \item[(1)] \(F(x)=cx+\Tr_m^n\!\left(x^{2^m+1}+x^{(2^{2m}+2^m)/2}\right)\);
  \item[(2)] \(F(x)=cx+\Tr_m^n\!\left(x^{(2^{2m}+2^m)/2}
                          +x^{(2^{2m}+2^m)/4}\right)\).
\end{enumerate}
\end{lemma}

\begin{lemma}[{\cite{LiLiZhang2026}}]
\label{lem:two-to-one-relative-trace}
Let \(n=km\), where \(k\in\{3,5\}\) and \(m\) is a positive integer
satisfying \(m\equiv3\pmod6\). Then the following
functions are \(2\)-to-\(1\) over \(\F_{2^n}\):
\begin{enumerate}
  \item[(1)] \(F(x)=x+\Tr_k^n(x^6)\);
  \item[(2)] \(F(x)=x+\Tr_k^n(x^{2^{k+1}+4})\).
\end{enumerate}
\end{lemma}

\subsection{Binary linear codes}

An $[N,K,d]$ code $\mathcal{C}$ over the finite field $\mathbb{F}_2$
is a $K$-dimensional linear subspace of $\mathbb{F}_2^N$
with minimum Hamming distance $d$.
For \(\bc=(c_1,\ldots,c_N)\in\C\), its \emph{support} and
\emph{Hamming weight} are
\[
  \operatorname{Supp}(\bc)=\{i\in\{1,\ldots,N\}:c_i\ne0\}
  \quad\text{and}\quad
  \wt(\bc)=|\operatorname{Supp}(\bc)|,
\]
respectively. The \emph{dual code} is
\[
  \C^\perp=\{\bc'\in\F_2^N:\bc\cdot\bc'=0
  \text{ for every }\bc\in\C\},
\]
and its minimum distance is denoted by \(d^\perp\).

Let \(A_i\) denote the number of codewords of weight \(i\) in
\(\C\). The sequence \((1,A_1,\ldots,A_N)\) is the
\emph{weight distribution} of \(\C\), and
\[
  1+A_1z+A_2z^2+\cdots+A_Nz^N
\]
is its \emph{weight enumerator}. If \(\C\) has exactly \(t\) nonzero weights,
then it is called a \emph{\(t\)-weight code}.

A binary linear code is \emph{projective} if a generator matrix of $\mathcal{C}$ has no
zero column and no two equal columns; equivalently, \(d^\perp\geq3\).

Let \(A_i^\perp\) denote the number of codewords of weight \(i\) in
\(\C^\perp\). The first three Pless power moments are given by
\cite[p.~260, Eq.~(7.8)]{HuffmanPless2003}
\begin{equation}\label{pless}
  \begin{aligned}
    \sum_{i=0}^{N}A_i
      &=2^K,\\
    \sum_{i=0}^{N}iA_i
      &=2^{K-1}(N-A_1^\perp),\\
    \sum_{i=0}^{N}i^2A_i
      &=2^{K-2}\bigl[N(N+1)-2NA_1^\perp+2A_2^\perp\bigr].
  \end{aligned}\end{equation}

Let \(D=\{d_1,\ldots,d_\ell\}\subseteq\F_{2^n}^*\). The binary linear
code defined by \(D\) is
\begin{equation}
  \C_D
  =\left\{
    \bc_D(a)=\bigl(\Tr_n(ad_1),\ldots,\Tr_n(ad_\ell)\bigr):
    a\in\F_{2^n}
   \right\}.
  \label{eq:defining-set-code}
\end{equation}
It has length \(\ell\) and dimension at most \(n\).
More precisely, its dimension is \(n-\dim K_D\), where \(K_D\) is the
\(\F_2\)-vector space
\begin{equation}
\label{eq:kernel-D}
  \begin{aligned}
  K_D
  &=\{a\in\F_{2^n}:\Tr_n(ay)=0\text{ for all }y\in D\}\\
  &=\left\{
    a\in\F_{2^n}:
    \sum_{y\in D}(-1)^{\Tr_n(ay)}=|D|
  \right\}.
  \end{aligned}
\end{equation}

A nonzero codeword \(\bc\in\C\) is \emph{minimal} if, for every
\(\bc'\in\C\), \(\operatorname{Supp}(\bc')\subseteq\operatorname{Supp}(\bc)\)
implies \(\bc'\in\{0,\bc\}\). The code \(\C\)
is \emph{minimal} if every nonzero codeword is minimal.
The following is a sufficient condition for a binary linear code to be minimal.

\begin{lemma}\cite[Ashikhmin-Barg]{{AshikhminBarg1998}}
\label{lem:AB-condition}
Let \(\C\) be a binary linear code. Denote by \(w_{\min}\) and
\(w_{\max}\) the minimum and maximum Hamming weights of its
nonzero codewords, respectively. If
\[
  \frac12<\frac{w_{\min}}{w_{\max}},
\]
then \(\C\) is minimal.
\end{lemma}

\subsection{Cartesian-product trace codes}
\label{sec:product-trace-codes}

Let \(D_1,D_2\subseteq\F_{2^n}^*\) be nonempty defining sets.
Consider the binary linear code
\begin{equation}
  \C_{D_1,D_2}
  =\left\{
    \bc_{a,b}:=
    \bigl(\Tr_n(ad+be)\bigr)_{(d,e)\in D_1\times D_2}:
    a,b\in\F_{2^n}
   \right\}.
  \label{eq:product-code}
\end{equation}
We call \(\C_{D_1,D_2}\) a \emph{Cartesian-product trace code},
as its coordinates are indexed by the Cartesian product
\(D_1\times D_2\).
Its length is \(|D_1||D_2|\), and its dimension is at most \(2n\).

For \(i=1,2\), let \(\C_{D_i}\) be defined by
\eqref{eq:defining-set-code} with defining set \(D_i\).
Since
\[
\begin{aligned}
  \bc_{a,b}
  &=u\otimes\mathbf{1}_{|D_2|}
    +\mathbf{1}_{|D_1|}\otimes v,
  u&=\bigl(\Tr_n(ad)\bigr)_{d\in D_1}\in\C_{D_1},
  v&=\bigl(\Tr_n(be)\bigr)_{e\in D_2}\in\C_{D_2},
\end{aligned}
\]
the code \(\C_{D_1,D_2}\) is exactly the binary SR-sum of
\(\C_{D_1}\) and \(\C_{D_2}\) introduced in
\cite[Definition~2.1]{Kwiatkowski2026SRSum}.

The following lemmas, which show that the basic parameters of
\(\C_{D_1,D_2}\) are completely determined by those of the
constituent codes, serve as the key ingredient for determining
the dimensions and Hamming weights of binary linear codes in
Section~\ref{sec:families}.

\begin{lemma}[{\cite[Lemma~3.2 and Remark~3.3]{Kwiatkowski2026SRSum}}]
\label{lem:product-weight}
Let \(D_1,D_2\) be nonempty subsets of \(\F_{2^n}^*\).
For \(a,b\in\F_{2^n}\), put
\(u=\wt\bigl(\bc_{D_1}(a)\bigr)\) and
\(v=\wt\bigl(\bc_{D_2}(b)\bigr)\), where
\(\bc_{D_1}(a)\in\C_{D_1}\) and
\(\bc_{D_2}(b)\in\C_{D_2}\), and the constituent codes
\(\C_{D_i}\), \(i\in\{1,2\}\), are defined by
\eqref{eq:defining-set-code}.
Then the codeword \(\bc_{a,b}\) of \(\C_{D_1,D_2}\)
has Hamming weight
\begin{equation}
  |D_2|u+|D_1|v-2uv.
  \label{eq:product-weight}
\end{equation}
\end{lemma}

\begin{remark}
Indeed, \eqref{eq:product-weight} is the binary case of
\cite[Lemma~3.2]{Kwiatkowski2026SRSum} in view of
\cite[Remark~3.3]{Kwiatkowski2026SRSum}:
every binary code has a uniform distribution of nonzero field
elements, and the general formula
\(an_2+bn_1-\frac{q}{q-1}ab\) reduces to
\eqref{eq:product-weight} when \(q=2\).
\end{remark}
Applying {\cite[Lemma~2.2]{Kwiatkowski2026SRSum}}, we arrive at an analogous result, which serves to determine the dimension of the binary code $\C_{D_1,D_2}$.
\begin{lemma}
\label{lem:product-kernel}
Let \(D_1,D_2\) be nonempty subsets of \(\F_{2^n}^*\).
Define
\(\Phi\colon\F_{2^n}\times\F_{2^n}\to\C_{D_1,D_2}\)
by \(\Phi(a,b)=\bc_{a,b}\), and let \(K_{D_i}\),
\(i=1,2\), be as in \eqref{eq:kernel-D}.
\begin{enumerate}
\item[\textup{(i)}]
If at least one of \(\C_{D_1},\C_{D_2}\) does not
contain the all-one codeword, then
\[
\begin{aligned}
  \ker(\Phi)&=K_{D_1}\times K_{D_2},
  \dim\C_{D_1,D_2}
  &=\dim\C_{D_1}+\dim\C_{D_2}.
\end{aligned}
\]

\item[\textup{(ii)}]
If both \(\C_{D_1}\) and \(\C_{D_2}\) contain the all-one
codeword, say \(\bc_{D_1}(a^*)=\mathbf{1}\) and
\(\bc_{D_2}(b^*)=\mathbf{1}\), then
\[
\begin{aligned}
  \ker(\Phi)
  &=\bigl(K_{D_1}\times K_{D_2}\bigr)
    \oplus\bigl\langle(a^*,b^*)\bigr\rangle,
  \dim\C_{D_1,D_2}
  &=\dim\C_{D_1}+\dim\C_{D_2}-1.
\end{aligned}
\]
\end{enumerate}
\end{lemma}

\begin{proof}
The inclusion \(K_{D_1}\times K_{D_2}\subseteq\ker(\Phi)\)
is clear.
Conversely, let \((a,b)\in\ker(\Phi)\), i.e.,
\(\Tr_n(ad)+\Tr_n(be)=0\) for all
\((d,e)\in D_1\times D_2\).
Fixing \(e_0\in D_2\) shows that \(\Tr_n(ad)\) is constant
on \(D_1\), say equal to \(\varepsilon\in\F_2\);
fixing \(d_0\in D_1\) shows that \(\Tr_n(be)\) is constant
on \(D_2\) with the same value \(\varepsilon\).
If \(\varepsilon=0\), then
\((a,b)\in K_{D_1}\times K_{D_2}\).
If \(\varepsilon=1\), then
\(\bc_{D_1}(a)=\mathbf{1}\) and
\(\bc_{D_2}(b)=\mathbf{1}\), so both constituent codes
contain the all-one word.
In case \textup{(i)}, this alternative is excluded by hypothesis.
Hence, \(\varepsilon=0\) for all \((a,b)\in\ker(\Phi)\)
and \(\ker(\Phi)=K_{D_1}\times K_{D_2}\).

In case \textup{(ii)}, \((a^*,b^*)\in\ker(\Phi)\) since
\(\Tr_n(a^*d)+\Tr_n(b^*e)=1+1=0\) for all \((d,e)\),
and \((a^*,b^*)\notin K_{D_1}\times K_{D_2}\) since
\(a^*\notin K_{D_1}\).
Moreover, every \((a,b)\in\ker(\Phi)\) with
\(\varepsilon=1\) satisfies
\(a-a^*\in K_{D_1}\) and \(b-b^*\in K_{D_2}\), since
\(\bc_{D_1}(a)=\bc_{D_1}(a^*)=\mathbf{1}\) and
\(\bc_{D_2}(b)=\bc_{D_2}(b^*)=\mathbf{1}\).
Hence
\[
  \ker(\Phi)
  =(K_{D_1}\times K_{D_2})
    \oplus\langle(a^*,b^*)\rangle.
\]

The dimension formulas follow from
\(\dim\C_{D_1,D_2}=2n-\dim\ker(\Phi)\) and
\(\dim\C_{D_i}=n-\dim K_{D_i}\) for \(i=1,2\).
\end{proof}
From the binary linear code \(\C_{D_1,D_2}\) constructed in \eqref{eq:product-code}, we verify that it is a projective code, as shown below.
\begin{lemma}
\label{lem:product-projective}
Let \(D_1,D_2\) be nonempty  subsets of \(\F_{2^n}^*\).
Then the binary linear code \(\C_{D_1,D_2}\) defined by
\eqref{eq:product-code} is projective, i.e. the minimal distance $d^\perp$ of \(\C_{D_1,D_2}^\perp\) is $d^\perp\geq 3$.
\end{lemma}

\begin{proof}
Let \(G\) be a full-rank generator matrix of
\(\C_{D_1,D_2}\), with column vectors
\(\boldsymbol{g}_{d,e}\) indexed by
\((d,e)\in D_1\times D_2\).

For \(t\in\F_{2^n}\), \(\Tr_n(xt)=0\) for all
\(x\in\F_{2^n}\) if and only if \(t=0\).

Suppose that \(\boldsymbol{g}_{d,e}=\boldsymbol{0}\).
Since the rows of \(G\) span \(\C_{D_1,D_2}\), we have
\[
  \Tr_n(ad+be)=0
  \qquad\text{for all }a,b\in\F_{2^n}.
\]
Putting \(b=0\) and \(a=0\) separately, we obtain
\[
  \Tr_n(ad)=0 \quad\text{for all }a\in\F_{2^n},
  \qquad
  \Tr_n(be)=0 \quad\text{for all }b\in\F_{2^n}.
\]
This means that \(d=e=0\),
contrary to \(D_1,D_2\subseteq\F_{2^n}^*\).
Hence all column vectors of \(G\) are nonzero.

Now suppose that
\(\boldsymbol{g}_{d,e}=\boldsymbol{g}_{d',e'}\).
Then
\[
  \Tr_n\bigl(a(d+d')+b(e+e')\bigr)=0
  \qquad\text{for all }a,b\in\F_{2^n}.
\]
Putting \(b=0\) and \(a=0\) separately and applying
the same fact gives
\[
  d+d'=0,\qquad e+e'=0.
\]
Thus \((d,e)=(d',e')\), and the column vectors of \(G\)
are pairwise distinct.

Hence, \(G\) has no zero column and no two equal columns, and then \(\C_{D_1,D_2}\) is projective.
\end{proof}

\subsection{Walsh Transforms and Quadratic Functions}
Let $F(x)$ be a mapping from $\F_{2^n}$ to itself with $F(0)=0$. The
\emph{Walsh transform} of $F(x)$ at
$(a,b)\in\F_{2^n}\times\F_{2^n}$ is defined by
\begin{equation}\label{eq:walsh}
W_F(a,b)=\sum_{x\in\F_{2^n}}(-1)^{\Tr_n(ax+bF(x))}.
\end{equation}

From {\cite[Subsection~3.2]{MesnagerQianCao2023FurtherProjective}}, we have the following lemma.
\begin{lemma}
\label{lem:trace-slice-sum}
Let $F(x)$ be a two-to-one function from $\F_{2^n}$ to itself with \(F(0)=0\). For \(\alpha\in\F_{2^n}^*\) and \(\eta\in\F_2\), set
\(
{D_F}=\{y\in\operatorname{Im}(F)\setminus\{0\}:
      \Tr_n(\alpha y)=\eta\},
\) and define \(\C_{D_F}\) as in \eqref{eq:defining-set-code}. Let $S_{D_F}(a)=\sum_{d\in {D_F}}(-1)^{\Tr_n(ad)}, a\in\F_{2^n}$. Then
\[
  |{D_F}|
  =\frac{2^n+(-1)^\eta W_F(0,\alpha)}4
   -\frac{1+(-1)^\eta}{2},
\]
and
\[
  S_{D_F}(a)
  =\frac{W_F(0,a)+(-1)^\eta W_F(0,a+\alpha)}4
   -\frac{1+(-1)^\eta}{2},
\]
for every \(a\in\F_{2^n}\).
 Furthermore, the Hamming weight of a codeword \(\bc_{D_F}(a)\in\C_{D_F}\)
\[
  \wt\bigl(\bc_{D_F}(a)\bigr)=\frac{|{D_F}|-S_{D_F}(a)}2.
\]
\end{lemma}
In the following, we present the parameters of the duals of the binary linear codes defined
in Lemma \ref{lem:trace-slice-sum} obtained in \cite{MesnagerQianCao2023FurtherProjective}.
\begin{lemma} [{\cite[Theorem~4.8]{MesnagerQianCao2023FurtherProjective}}]
\label{lem:dual}
Let $F(x)$ be a two-to-one function from $\F_{2^n}$ to itself with \(F(0)=0\). For \(\alpha\in\F_{2^n}^*\) and \(\eta\in\F_2\), set
\(
{D_F}=\{y\in\operatorname{Im}(F)\setminus\{0\}:
      \Tr_n(\alpha y)=\eta\},
\) and define \(\C_{D_F}\) as in \eqref{eq:defining-set-code}. Let $\C_{{D_F}}^\perp$ be the dual code of $\C_{D_F}$ and $K_{D_F}$ be defined as in (\ref{eq:kernel-D}). Then $\C_{{D_F}}^\perp$  is a $[\frac{2^n+(-1)^\eta W_F(0,\alpha)}4
   -\frac{1+(-1)^\eta}{2},\frac{2^n+(-1)^\eta W_F(0,\alpha)}4
   -\frac{1+(-1)^\eta}{2}-(n-\dim K_{D_F})]$ binary
linear code with the minimum distance $d^\perp$ satisfying
\begin{itemize}
  \item if $\eta=0$, then $3\leq d^\perp\leq 4$;
  \item if $\eta=1$, then $d^\perp=4$.
\end{itemize}
\end{lemma}

The following lemma will be used to determine the weight
distributions of the codes constructed in Section~\ref{sec:families}, which comes from {\cite[Proposition~55]{Carlet2021Boolean}}.
\begin{lemma}[{\cite[Proposition~55]{Carlet2021Boolean}}]
\label{lem:quadratic-sum}
Let \(V\) be an \(N\)-dimensional vector space over \(\F_2\) and
\(Q\colon V\to\F_2\) be a quadratic form. The symplectic form associated to \(Q\) is
\[
  B_Q(u,v)=Q(u+v)+Q(u)+Q(v).
\]
Define the kernel of \(B_Q\) by
\[
  K_{B_Q}=\{u\in V:B_Q(u,v)=0,\ \text{ for all } v\in V\},
  \qquad \kappa=\dim K_{B_Q}.
\]
Then
\[
  \sum_{x\in V}(-1)^{Q(x)}
  =
  \begin{cases}
    0,
      & Q(x)\ne0\text{ for some }x\in K_{B_Q},\\[2mm]
    \pm2^{(N+\kappa)/2},
      & Q(x)=0\text{ for all }x\in K_{B_Q}.
  \end{cases}
\]
\end{lemma}

\subsection{Jacobi symbol}
Next, we recall the definition of the Jacobi symbol, which is a generalization of the Legendre symbol.
\begin{definition}[\cite{B,H}]\label{def:jacobi}
Let \(n\) be an odd positive integer with the prime factorization
\[
n = p_1^{a_1}\, p_2^{a_2}\cdots p_k^{a_k},
\]
where the prime numbers \(p_1, p_2, \ldots, p_k\) are distinct, and let \(x\) be an integer.
The \emph{Jacobi symbol} \(\left(\dfrac{x}{n}\right)\) is defined as the product of the
Legendre symbols corresponding to the prime factors of \(n\):
\[
\left(\frac{x}{n}\right)
= \left(\frac{x}{p_1}\right)^{a_1}
  \left(\frac{x}{p_2}\right)^{a_2}\cdots
  \left(\frac{x}{p_k}\right)^{a_k},
\]
where each \(\left(\dfrac{x}{p_i}\right)\) is a Legendre symbol.
If \(n\) is prime, then the Jacobi symbol is the same as the Legendre symbol. The \emph{Legendre symbol} \(\left(\dfrac{x}{p}\right)\) is defined for all integers
\(x\) and all odd primes \(p\) by
\[
\left(\frac{x}{p}\right) =
\begin{cases}
0, & \text{if } x \equiv 0 \pmod{p}; \\[4pt]
1, & \text{if } x \not\equiv 0 \pmod{p} \text{ and } x \text{ is a square,} \\
   & \text{i.e., there is an element } y \text{ such that } x \equiv y^2 \pmod{p}; \\[4pt]
-1, & \text{if } x \not\equiv 0 \pmod{p} \text{ and } x \text{ is a non-square.}
\end{cases}
\]
\end{definition}

\begin{lemma}[{\cite[Proposition~5.2.2]{IrelandRosen1990}}]\label{lem:2-n-jacobi}
Let $n$ be a positive odd integer. Then the Jacobi symbol
$\left(\frac{2}{n}\right)$ satisfies
$\left(\frac{2}{n}\right)=(-1)^{(n^2-1)/8}$; equivalently,
$\left(\frac{2}{n}\right)=1$ if $n\equiv\pm1\pmod 8$ and
$\left(\frac{2}{n}\right)=-1$ if $n\equiv\pm3\pmod 8$.
\end{lemma}

For any $a$ and $b$ in $\mathbb{F}_{2^n}$, we define the following exponential sum
\[
S_h(a,b) = \sum_{x\in\mathbb{F}_{2^n}} (-1)^{\mathrm{Tr}_n\left(a x^{2^h+1}+b x\right)}.
\]

\begin{lemma}\label{lem:2.16} \cite[Theorem 4.6]{Coulter1999}
Let $t = \gcd(h,n)$ and $n/t$ be odd. Then
\[
S_h(1,1) = \left(\frac{2}{n/t}\right)^t 2^{\frac{n+t}{2}},
\]
where $\bigl(\cdot\bigr)$ is the Jacobi symbol.
\end{lemma}

\section{Binary Linear Codes from Two-to-One Functions}
\label{sec:families}

In this section, we will propose several families of binary linear codes
with few weights, which are constructed from known two-to-one functions.
According to different forms of \(n\) (\(=2m, 2m+1, 3m, km\))
in Lemmas~2.1--2.7, we divide them into four subsections. Finally, we investigate the minimality of the constructed codes.

\subsection{The case \(n=2m\)}
\label{sec:family-I}

In this subsection,  binary linear codes are derived from two-to-one functions
in Lemmas~\ref{lem:two-to-one-quadratic}
and~\ref{lem:two-to-one-quadratic-delta}.

Let \(m\geq4\) be even and \(n=2m\).
Choose \(\rho\in \F_{2^n}\) such that
\(d_\rho=\rho^{2^m}+\rho\in\F_{2^m}\setminus\{0,1\}\),
and choose \(\delta\in \F_{2^n}\) with \(\Tr_n(\delta)=1\).
Let
\begin{equation}
  \begin{aligned}
  F_1(x)&=(x^{2^m}+x+\rho)^3+x+\rho^3,\\
  F_2(x)&=(x^2+x+\delta)^{2^m+1}+x+\delta^{2^m+1}.
  \end{aligned}
  \label{eq:family-I-functions}
\end{equation}
It is easy to know that \(F_1(x)\) and \(F_2(x)\) are two-to-one
from Lemma~\ref{lem:two-to-one-quadratic}
(taking \(i=1\), \(c=1\), and \(\delta=\rho\))
and Lemma~\ref{lem:two-to-one-quadratic-delta}, respectively.
Note that \(F_1(0)=F_2(0)=0\).

Set
\(D_{F_1}=\operatorname{Im}(F_1)\setminus\{0\}\).
By \cite[Theorem~4(2)]{MesnagerQianCaoYuan2023}, the code
\(\C_{D_{F_1}}\) is a binary one-weight code with parameters
\([2^{n-1}-1,\,n-1,\,2^{n-2}]\)
and weight enumerator $1+(2^{n-1}-1)z^{2^{n-2}}.$ The kernel computation in
\cite[proof of Theorem~4(2), Eq.~(17)]{MesnagerQianCaoYuan2023},
specialized to \(i=1\) and \(\delta=\rho\), gives
\[
  \begin{aligned}
  K_{D_{F_1}}&=\{a\in\F_{2^n}:\Tr_n(ay)=0,\ \forall y\in D_{F_1}\}\\
  &=\{0,\lambda_\rho\},
  \end{aligned}
\]
where
\begin{equation}
  \lambda_\rho=\frac{d_\rho}{(1+d_\rho)^4}\in\F_{2^m}^*.
  \label{eq:family-I-normal}
\end{equation}

Let
\(H_{\lambda_\rho}
  =\{y\in\F_{2^n}:\Tr_n(\lambda_\rho y)=0\}.
\)
Obviously, \(\operatorname{Im}(F_1)\subseteq H_{\lambda_\rho}\). Since
\(F_1\) is two-to-one, both sets have \(2^{2m-1}\) elements, and we get \(\operatorname{Im}(F_1)=H_{\lambda_\rho}\).
Fix \(\theta\in\F_{2^n}\setminus\{0,\lambda_\rho\}\) and define
\begin{equation}
  \begin{aligned}
  D_{F_1,\theta}
  &=\{y\in D_{F_1}:\Tr_n(\theta y)=0\}\\
  &=(H_{\lambda_\rho}\cap H_\theta)\setminus\{0\}.
  \end{aligned}
  \label{eq:family-I-first-set}
\end{equation}
Set \(D_{F_2}=\operatorname{Im}(F_2)\setminus\{0\}\).
Define
\begin{equation}
  D_{F_2,1}
  =\{y\in D_{F_2}:\Tr_n(y)=0\}.
  \label{eq:family-I-second-set}
\end{equation}

Next, we present a family of one-weight and a family of
three-weight binary linear codes from the 2-to-1 functions listed in \eqref{eq:family-I-functions}.

\begin{theorem}
\label{lem:family-I-first-factor}
Let \(m\geq4\) be even and \(n=2m\). Let \(F_1\) and \(D_{F_1,\theta}\) be
given by \eqref{eq:family-I-functions} and
\eqref{eq:family-I-first-set}, respectively.
Define \(\C_{D_{F_1,\theta}}\) as in
\eqref{eq:defining-set-code}. Then \(\C_{D_{F_1,\theta}}\) is a one-weight binary linear
code with parameters $[2^{n-2}-1,\,n-2,\,2^{n-3}]$ and weight enumerator $1+(2^{n-2}-1)z^{2^{n-3}}.$
\end{theorem}

\begin{proof}
Put \(V=H_{\lambda_\rho}\cap H_\theta\).
Since \(\theta\notin\{0,\lambda_\rho\}\), the
linear forms
\[
  y\longmapsto\Tr_n(\lambda_\rho y),
  \qquad
  y\longmapsto\Tr_n(\theta y)
\]
are linearly independent. Hence \(\dim V=n-2\). Since
\(D_{F_1,\theta}=V\setminus\{0\}\), we have
\(|D_{F_1,\theta}|=|V|-1=2^{n-2}-1\).
As the definition of \(K_{D_{F_1,\theta}}\) in \eqref{eq:kernel-D}, we have
\[
  \begin{aligned}
  K_{D_{F_1,\theta}}
  &=\{a\in\F_{2^n}:\Tr_n(ay)=0
      \text{ for all }y\in D_{F_1,\theta}\}\\
  &=\{a\in\F_{2^n}:\Tr_n(ay)=0
      \text{ for all }y\in V\}\\
  &=V^\perp
    =\operatorname{span}_{\F_2}\{\lambda_\rho,\theta\}\\
  &=\{0,\lambda_\rho,\theta,\lambda_\rho+\theta\}.
  \end{aligned}
\]
Therefore \(\dim K_{D_{F_1,\theta}}=2\), and then
\(\dim\C_{D_{F_1,\theta}}=n-\dim K_{D_{F_1,\theta}}=n-2\). For
\(a\notin K_{D_{F_1,\theta}}\), let
\(L_a\colon V\to\F_2\) be given by
\(L_a(y)=\Tr_n(ay)\). This is a nonzero linear form, so
\(\dim\ker(L_a)=n-3\), and the Hamming weight of a codeword
\(\bc_{D_{F_1,\theta}}(a)\) in
\(\C_{D_{F_1,\theta}}\) is given by
\[
  \begin{aligned}
  \wt\bigl(\bc_{D_{F_1,\theta}}(a)\bigr)
  &=\left|\{y\in V:\Tr_n(ay)=1\}\right|\\
  &=|V|-|\ker(L_a)|\\
  &=2^{n-2}-2^{n-3}=2^{n-3}.
  \end{aligned}
\]
Hence, every nonzero codeword has weight \(2^{n-3}\). Since
\(\dim\C_{D_{F_1,\theta}}=n-2\), the code has \(2^{n-2}-1\) nonzero codewords.
This completes the proof.
\end{proof}
\begin{example}
Let \(m=4\). The code \(\C_{D_{F_1,\theta}}\) in Theorem~\ref{lem:family-I-first-factor} is a binary linear code with parameters
\([63,6,32]\). Its weight enumerator is $1+63z^{32}.$ The code \(\C_{D_{F_1,\theta}}\) is optimal by the online Database \cite{Grassl2019}.
\end{example}

\begin{theorem}
\label{lem:family-I-second-factor}
Let \(m\geq4\) be even and \(n=2m\). Let \(F_2\) and \(D_{F_2,1}\) be given by
\eqref{eq:family-I-functions} and \eqref{eq:family-I-second-set}, respectively.
Define \(\C_{D_{F_2,1}}\) as in \eqref{eq:defining-set-code}.
Then \(\C_{D_{F_2,1}}\) is a three-weight
binary linear code with parameters $
  [2^{n-2}-1,\,n-1,\,2^{n-3}-2^{m-1}].$
Its weight distribution is given in
Table~\ref{tab:family-I-second-factor}.
\begin{table}[H]
\centering
\caption{The weight distribution of \(\C_{D_{F_2,1}}\) in Theorem \ref{lem:family-I-second-factor} }
\label{tab:family-I-second-factor}
\begin{tabular}{@{}cc@{}}
\toprule
Weight & Multiplicity\\
\midrule
\(0\) & \(1\)\\
\(2^{n-3}-2^{m-1}\) & \(2^{n-5}+2^{m-3}\)\\
\(2^{n-3}\) & \(7\cdot2^{n-4}-1\)\\
\(2^{n-3}+2^{m-1}\) & \(2^{n-5}-2^{m-3}\)\\
\bottomrule
\end{tabular}
\end{table}
\end{theorem}

\begin{proof}
Since \((x^2+x+\delta)^{2^m+1}\) and \(\delta^{2^m+1}\) belong to
\(\F_{2^m}\), and \(\Tr_n(z)=0\) for every \(z\in\F_{2^m}\), we have
\(\Tr_n(F_2(x))=\Tr_n(x)\). From Lemma \ref{lem:trace-slice-sum}, we first shall determine the values of the Walsh transform $W_{F_2}(0,1)$ and $W_{F_2}(0,a)+W_{F_2}(0,a+1)$. Obviously, $W_{F_2}(0,1)=\sum_{x\in\F_{2^n}}(-1)^{\Tr_n(F_2(x))}=\sum_{x\in\F_{2^n}}(-1)^{\Tr_n(x)}=0.$ Hence, the length of the code \(\C_{D_{F_2,1}}\) is $|D_{F_2,1}|=2^{n-2}-1.$

For any $a\in \F_{2^n}$, set
\(T(a)=\sum_{x\in H_1}(-1)^{\Tr_n(aF_2(x))}\), where $H_1=\{x\in \F_{2^n}: \Tr_n(x)=0\}$. Then
\[
  \begin{aligned}
  W_{F_2}(0,a)+W_{F_2}(0,a+1)
  &=\sum_{x\in\F_{2^n}}
    (-1)^{\Tr_n(aF_2(x))}
    \left(1+(-1)^{\Tr_n(F_2(x))}\right)\\
  &=2\sum_{x\in H_1}(-1)^{\Tr_n(aF_2(x))}\\
  &=2T(a).
  \end{aligned}
\]

Therefore, the Hamming weight of a codeword  $\bc_{D_{F_2,1}}(a)\in \C_{D_{F_2,1}}$  is
\[
  \wt\bigl(\bc_{D_{F_2,1}}(a)\bigr)
  =2^{n-3}-\frac{T(a)}{4}.
\]
It remains to determine \(T(a)\).

Since \(F_2(x+1)=F_2(x)+1\) and \(1\in H_1\), the
substitution \(x\mapsto x+1\) gives
\[
  \begin{aligned}
  T(a)
  &=\sum_{x\in H_1}(-1)^{\Tr_n(aF_2(x+1))}\\
  &=(-1)^{\Tr_n(a)}T(a).
  \end{aligned}\]
It follows that \(T(a)=0\) provided \(\Tr_n(a)=1\).

Suppose now that \(\Tr_n(a)=0\), and define the \(\F_2\)-linear map
\[
  L_0\colon H_1\to\F_{2^n},
  \qquad L_0(x)=x^2+x.
\]
Since \(m\) is even, choose \(\omega\in\F_4\setminus\F_2\subseteq\F_{2^m}\)
such that \(\omega^2+\omega=1\). For \(x\in H_1\),
\(\Tr_n(L_0(x))=0\), and
\[
  \begin{aligned}
  \Tr_n\bigl(\omega L_0(x)\bigr)
  &=\Tr_n(\omega x^2)+\Tr_n(\omega x)\\
  &=\Tr_n(\omega^2x)+\Tr_n(\omega x)\\
  &=\Tr_n\bigl((\omega^2+\omega)x\bigr)\\
  &=\Tr_n(x)=0.
\end{aligned}
\]
Moreover, \(\ker(L_0)=\{0,1\}\). Set
\(U=\{L_0(x):x\in H_1\}\). Then,
\[
  \begin{aligned}
  \dim U
  &=\dim H_1-\dim\ker(L_0)\\
  &=(n-1)-1\\
  &=n-2.
  \end{aligned}
\]
The two trace forms with coefficients \(1\) and \(\omega\) are linearly
independent. Hence,
\[
  U=\{u\in\F_{2^n}:\Tr_n(u)=\Tr_n(\omega u)=0\}
  =\F_4^\perp.
\]
In particular, \(U^\perp=\F_4\).

For \(u=L_0(x)\), we have
\[
  F_2(x)
  =u^{2^m+1}+\delta u^{2^m}+\delta^{2^m}u+x.
\]
Since \(\Tr_n(a)=0\), the linear form \(x\mapsto\Tr_n(ax)\) vanishes
on \(\ker(L_0)=\{0,1\}\). Therefore, it induces a linear
form
\[
  \ell_a\colon U\to\F_2,
  \qquad
  \ell_a(L_0(x))=\Tr_n(ax).
\]
Define
\[
  f_a(u)
  =\Tr_n\!\bigl(a(u^{2^m+1}+\delta u^{2^m}
                     +\delta^{2^m}u)\bigr)+\ell_a(u).
\]
Each \(u\in U\) has two preimages under \(L_0\), and then
\[
  T(a)=2\sum_{u\in U}(-1)^{f_a(u)}.
\]

We shall consider two cases for the rest of the
proof depending on the space where $a$ belongs to.

\textbf{Case 1:} \(a\in\F_{2^m}\). For every \(u\in\F_{2^n}\), we have
\(u^{2^m+1}+\delta u^{2^m}+\delta^{2^m}u\in\F_{2^m}\). It follows that
\(\Tr_n(aF_2(x))=\Tr_n(ax)\), and then
\(T(a)=\sum_{x\in H_1}(-1)^{\Tr_n(ax)}\).
Since \(H_1^\perp=\F_2\), we have
\[
  T(a)=
  \begin{cases}
    2^{n-1}, &{\rm if}~ a\in\{0,1\},\\
    0, & {\rm if}~a\in\F_{2^m}\setminus\{0,1\}.
  \end{cases}
\]

\textbf{Case 2:} \(a\notin\F_{2^m}\).  Let $Q(u)=f_a(u)$. Then the symplectic form of \(Q(u)\) is given by
\begin{align*}
  B_Q(u,v)
  &=Q(u+v)+Q(u)+Q(v)\\
  &=\Tr_n(a(u^{2^m}v+uv^{2^m}))\\
  &=\Tr_n\bigl((a+a^{2^m})v^{2^m}u\bigr), u,v\in U.
\end{align*}
From the definition of the kernel of $B_Q$ given in Lemma \ref{lem:quadratic-sum}, we have
\[
  \begin{aligned}
  K_{B_Q}
  &=\{v\in U:Av^{2^m}\in U^\perp\}, A=a+a^{2^m}\in \F_{2^m}^*\\
  &=\{v\in U:Av^{2^m}\in\F_4\}\\
  &=\{A^{-1}c:c\in\F_4\}\\
  &=\{0,A^{-1},A^{-1}\omega,A^{-1}(1+\omega)\}.
\end{aligned}
\]

In the following, we show that there exist some $a\in \{a\in \F_{2^n}\backslash \F_{2^m}: \Tr_n(a)=0\}$ such that $Q(u)=0$ for all $u\in K_{B_Q}.$ Moreover, $K_{B_Q}=\{0,A^{-1},A^{-1}\omega,A^{-1}(1+\omega)\}\subseteq \F_{2^m}$.  Note that $Q(u)
  =\Tr_n(aX(u))+\ell_a(u),$ where $X(u)=u^{2^m+1}+\delta u^{2^m}+\delta^{2^m}u$ and $\ell_a(u)=\ell_a(L_0(x_0))=\Tr_n(ax_0)),$ where $x_0$ is any preimage of $u$ under $L_0(x)=x^2+x$ in $H_1$. For $u\in \F_{2^m}$,  $X(u)=u^2+z_0u,$ where $z_0=\delta+\delta^{2^m}\in \F_{2^m}$. Thus, $\Tr_n(aX(u))=\Tr_m(\Tr_m^n(aX(u)))=\Tr_m(Au^2+Az_0u)$.

For $u=A^{-1}$, $\Tr_n(aX(A^{-1}))=\Tr_m(AA^{-2}+Az_0A^{-1})=\Tr_m(A^{-1}+z_0)=\Tr_m(A^{-1})+1$ (Since $\Tr_n(\delta)=1$, we have $\Tr_m(z_0)=\Tr_m(\delta+\delta^{2^m})=\Tr_m(\Tr_m^n(\delta))=1$). Obviously, $Q(A^{-1})=0$ if and only if $\Tr_n(ax_0))=\Tr_m(A^{-1})+1$, where $x_0^2+x_0=A^{-1}$; for $u=A^{-1}\omega$, $\Tr_n(aX(A^{-1}\omega))=\Tr_m(A^{-1}w^2+z_0w)$. Obviously, $Q(A^{-1}\omega)=0$ if and only if $\Tr_n(ax_0))=\Tr_m(A^{-1}w^2+z_0w)$, where $x_0^2+x_0=A^{-1}\omega$; and $\Tr_n(aX(A^{-1}(1+\omega)))=\Tr_n(aX(A^{-1}))+\Tr_n(aX(A^{-1}\omega)).$ Applying Lemma~\ref{lem:quadratic-sum} with
\(\dim U=2m-2\) and \(\dim K_{B_Q}=2\) gives
\[
  \sum_{u\in U}(-1)^{f_a(u)}\in\{0,\pm2^m\}.
\]
Thus,
\[
  T(a)\in\{0,\pm2^{m+1}\},
  \qquad
  a\notin\F_{2^m},\quad\Tr_n(a)=0.
\]

In summary, $T(a)=2^{n-1}$  if and only if $a\in\{0,1\}$; for \(a\notin\{0,1\}\), we have \(T(a)\in\{0,\pm2^{m+1}\}\).
%\[
 % T(a)=2^{n-1}\quad\Longleftrightarrow\quad a\in\{0,1\},
%\]
%whereas
%\(T(a)\in\{0,\pm2^{m+1}\}\) for \(a\notin\{0,1\}\).

Since
\(\wt\bigl(\bc_{D_{F_2,1}}(a)\bigr)=2^{n-3}-T(a)/4\),
the preceding evaluation of \(T(a)\) gives
\(\bc_{D_{F_2,1}}(a)=\boldsymbol 0\) if and only if
\(a\in\{0,1\}\). Then the dimension of $\C_{D_{F_2,1}}$ equals $n-1$ by Eq. (\ref{eq:kernel-D}). Furthermore, the Hamming nonzero weights of the codewords $\bc_{D_{F_2,1}}(a)$ in $\C_{D_{F_2,1}}$ are
%Therefore \(K_{D_{F_2,1}}=\{0,1\}\), and hence
%\(\dim\C_{D_{F_2,1}}=n-\dim K_{D_{F_2,1}}=2m-1\).
\[
  w_1=2^{n-3}-2^{m-1},
  \qquad
  w_2=2^{n-3},
  \qquad
  w_3=2^{n-3}+2^{m-1}.
\]
By Lemma \ref{lem:dual}, the dual code of $\C_{D_{F_2,1}}$ has Hamming weight no less than 3, and so we know that \(A_1^\perp=A_2^\perp=0\).
The Pless power moments in Eqs. (\ref{pless}) lead to the following system of
equations:

  \begin{equation}\label{eq:1}
  \begin{cases}
    \displaystyle\sum\nolimits_{i=1}^{3} A_{w_i}
      =2^{n-1}-1,\\[3pt]
    \displaystyle\sum\nolimits_{i=1}^{3}w_iA_{w_i}
      =2^{n-2}(2^{n-2}-1),\\[3pt]
   \displaystyle \sum\nolimits_{i=1}^{3}w_i^2A_{w_i}
      =2^{2n-5}(2^{n-2}-1).
  \end{cases}
  \end{equation}
Solving the system of equations in (\ref{eq:1}) yields the weight distribution of Table~\ref{tab:family-I-second-factor}.

This completes the proof.
\end{proof}
\begin{example}
Let \(m=6\). The code \(\C_{D_{F_2,1}}\) in Theorem~\ref{lem:family-I-second-factor} is a binary linear code with parameters
\([1023,11,480]\). Its weight enumerator is $1+136z^{480}+1791z^{512}+120z^{544}.$
\end{example}
\begin{remark}\label{re3.5}
The defining sets $D_{F_1,\theta}$ and $D_{F_2,1}$ are distinct.
Indeed, their equality would imply
$\mathcal{C}_{D_{F_1,\theta}}=\mathcal{C}_{D_{F_2,1}}$, whereas
Theorems \ref{lem:family-I-first-factor} and \ref{lem:family-I-second-factor} show that these codes have dimensions $2m-2$ and
$2m-1$, respectively.
\end{remark}

Building on the above two theorems, which characterize the parameters and weight distributions of the constituent codes \(\C_{D_{F_1,\theta}}\) and \(\C_{D_{F_2,1}}\), we are now in a position to determine the parameters of \(\mathcal{C}_{D_{F_1,\theta},D_{F_2,1}}\).
%By characterize the parameters and weight distributions of the constituent codes \(\C_{D_{F_1,\theta}}\) and \(\C_{D_{F_2,1}}\), which facilitates the following investigation of \(\mathcal{C}_{D_{F_1,\theta},D_{F_2,1}}\).
\begin{theorem}
\label{thm:family-I}
Let \(m\geq4\) be even and \(n=2m\). Let \(F_1\)
and \(F_2\) be given by \eqref{eq:family-I-functions}, and let
\(D_{F_1,\theta}\) and \(D_{F_2,1}\) be given by
\eqref{eq:family-I-first-set} and \eqref{eq:family-I-second-set}, respectively.
Define the  code
\(\C_{D_{F_1,\theta},D_{F_2,1}}\) as in
\eqref{eq:product-code}. Then \(\C_{D_{F_1,\theta},D_{F_2,1}}\) is a six-weight binary linear code with parameters $[
    (2^{n-2}-1)^2,\,
    2n-3,\,
    (2^{n-2}-1)(2^{n-3}-2^{m-1})]$. Its weight distribution is given in Table~\ref{tab:family-I-distribution}.
\begin{table}[H]
\centering
\caption{The weight distribution of
\(\C_{D_{F_1,\theta},D_{F_2,1}}\) in
Theorem~\ref{thm:family-I}.}
\label{tab:family-I-distribution}
\small
\renewcommand{\arraystretch}{1.12}
\begin{tabular}{@{}lc@{}}
\toprule
Weight & Multiplicity\\
\midrule
\(0\) & \(1\)\\
\((2^{n-2}-1)(2^{n-3}-2^{m-1})\)
  & \(2^{n-5}+2^{m-3}\)\\
\(2^{2n-5}-2^{n-2}-2^{m-1}\)
  & \((2^{n-2}-1)(2^{n-5}-2^{m-3})\)\\
\(2^{2n-5}-2^{n-2}\)
  & \((2^{n-2}-1)(7\cdot2^{n-4}-1)\)\\
\(2^{2n-5}-2^{n-2}+2^{m-1}\)
  & \((2^{n-2}-1)(2^{n-5}+2^{m-3})\)\\
\(2^{2n-5}-2^{n-3}\)
  & \(11\cdot2^{n-4}-2\)\\
\((2^{n-2}-1)(2^{n-3}+2^{m-1})\)
  & \(2^{n-5}-2^{m-3}\)\\
\bottomrule
\end{tabular}
\end{table}
\end{theorem}

\begin{proof} It is easy to know that the length of \(\C_{D_{F_1,\theta},D_{F_2,1}}\) is $|D_{F_1,\theta}|\times |D_{F_2,1}|=(2^{n-2}-1)^2$ from Theorems~\ref{lem:family-I-first-factor}
and~\ref{lem:family-I-second-factor}. Since the maximum weights of the linear codes $\C_{D_{F_1,\theta}}$ and $\C_{D_{F_2,1}}$ are both strictly less than their respective lengths, neither $\C_{D_{F_1,\theta}}$ nor $\C_{D_{F_2,1}}$ contains the all-one codeword. Therefore, according to Lemma \ref{lem:product-kernel}(i), the dimension of \(\C_{D_{F_1,\theta},D_{F_2,1}}\) is $\dim\C_{D_{F_1,\theta},D_{F_2,1}}=\dim\C_{D_{F_1,\theta}}
    +\dim\C_{D_{F_2,1}}=(n-2)+(n-1)=2n-3.$
%\[
 % \begin{aligned}
  %\dim\C_{D_{F_1,\theta},D_{F_2,1}}
  %&=\dim\C_{D_{F_1,\theta}}
  %  +\dim\C_{D_{F_2,1}}\\
  %&=(n-2)+(n-1)\\
  %&=2n-3.
  %\end{aligned}
%\]

Moreover, the Hamming weights of the codewords $\bc_{D_{F_1,\theta}}(a)$ in $\C_{D_{F_1,\theta}}$  and $\bc_{D_{F_2,1}}(b)$ in $\C_{D_{F_2,1}}$  satisfy
\(u=\wt(\bc_{D_{F_1,\theta}}(a))\in\{0,2^{n-3}\}\) and
\(v=\wt(\bc_{D_{F_2,1}}(b))\in\{0,2^{n-3}-2^{m-1},2^{n-3},2^{n-3}+2^{m-1}\}\), respectively. From Lemma \ref{lem:product-weight}, substituting the possible values of $u$  and $v$ to Eq. (\ref{eq:product-weight}) %$$|D_{F_2,1}|\cdot\wt(\bc_{D_{F_1,\theta}}(a))+|D_{F_1,\theta}|\cdot \wt(\bc_{D_{F_2,1}}(a))-2\wt(\bc_{D_{F_1,\theta}}(a))\cdot \wt(\bc_{D_{F_2,1}}(a))$$
yields all possible weights of \(\C_{D_{F_1,\theta},D_{F_2,1}}\), as listed in Table \ref{tab:family-I-distribution}.

Let \(w_1,w_2,\cdots, w_6\) denote the six nonzero weights listed in
Table~\ref{tab:family-I-distribution}. We now determine the number $A_{w_i}$ of codewords with weight $w_i$ in \(\C_{D_{F_1,\theta},D_{F_2,1}}\).
%By Lemma~\ref{lem:product-kernel}(i),
Note that each codeword in \(\C_{D_{F_1,\theta},D_{F_2,1}}\) corresponds to a unique
pair of constituent codewords. The weights \(w_1\) and \(w_6\) occur only
when the first constituent codeword has weight zero, whereas \(w_5\) arises from
the pairs of constituent codewords with weights \((0,2^{n-3})\) and \((2^{n-3},0)\). It follows from
Theorems~\ref{lem:family-I-first-factor} and~\ref{lem:family-I-second-factor} that
\[
\begin{aligned}
 A_{w_1}&=2^{n-5}+2^{m-3},\\
 A_{w_5}&=(7\cdot2^{n-4}-1)+(2^{n-2}-1)
          =11\cdot2^{n-4}-2,\\
 A_{w_6}&=2^{n-5}-2^{m-3}.
\end{aligned}
\]
From Lemma~\ref{lem:product-projective}, we know that the code \(\C_{D_{F_1,\theta},D_{F_2,1}}\) is projective, so
$A_1^{\perp}=A_2^{\perp}=0$. The first three Pless power
moments in \eqref{pless} lead to the following system of equations:
\begin{equation}\label{eq:thm-I-pless}
\begin{cases}
  \displaystyle\sum_{i=1}^{6}A_{w_i}=2^{2n-3}-1,\\[2mm]
  \displaystyle\sum_{i=1}^{6}w_iA_{w_i}=2^{2n-4}(2^{n-2}-1)^2,\\[2mm]
  \displaystyle\sum_{i=1}^{6}w_i^{2}A_{w_i}
    =2^{2n-5}(2^{n-2}-1)^2\bigl((2^{n-2}-1)^2+1\bigr).
\end{cases}
\end{equation}
Substituting the known $A_{w_1},A_{w_5},A_{w_6}$ into
\eqref{eq:thm-I-pless} and solving for $A_{w_2},A_{w_3},A_{w_4}$ yields
\begin{align*}
  A_{w_2}=(2^{n-2}-1)(2^{n-5}-2^{m-3}),\\
  A_{w_3}=(2^{n-2}-1)(7\cdot2^{n-4}-1),\\
  A_{w_4}=(2^{n-2}-1)(2^{n-5}+2^{m-3}).
\end{align*}
This gives the weight distribution in Table~\ref{tab:family-I-distribution}.
\end{proof}

\begin{example}
\label{ex:family-I-m4}
Let \(m=4\). The code \(\C_{D_{F_1,\theta},D_{F_2,1}}\) in Theorem~\ref{thm:family-I} is a binary linear code with parameters
\([3969,13,1512]\). Its weight enumerator is $1+10z^{1512}+378z^{1976}+6993z^{1984}
   +630z^{1992}+174z^{2016}+6z^{2520}.$
\end{example}

\subsection{The case \(n=2m+1\)}
\label{sec:family-II}
In this subsection, binary linear codes are derived from two-to-one functions in Lemmas~\ref{lem:two-to-one-odd}
and~\ref{lem:two-to-one-trace-odd}.

Let \(m\geq3\) be an integer and \(n=2m+1\). Let
\begin{equation}
  \begin{aligned}
  F_1(x)&=x^{2^{m+1}+2}+x^{2^{m+1}}+x^2+x,\\
  F_2(x)&=x+\Tr_n(x^3).
  \end{aligned}
  \label{eq:family-II-functions}
\end{equation}
It is easy to know that $F_1(x)$ and $F_2(x)$ are two-to-one from Lemma \ref{lem:two-to-one-odd}  and Lemma \ref{lem:two-to-one-trace-odd} (taking $r=1$), respectively. Note that \(F_1(0)=F_2(0)=0\).

For \(i\in\{1,2\}\), let \(D_{F_i}=\operatorname{Im}(F_i)\setminus\{0\}\)
and define
\begin{equation}
  D_{F_i,1}
  =\{y\in D_{F_i}:\Tr_n(y)=0\}.
  \label{eq:family-II-sets}
\end{equation}

Next, we present a family of two-weight binary linear codes
from the 2-to-1 functions listed in (\ref{eq:family-II-functions}).

\begin{theorem}
\label{lem:family-II-factors}
Let \(m\geq3\) be an integer and \(n=2m+1\). For \(i\in\{1,2\}\), let
\(F_i\) and \(D_{F_i,1}\) be given by \eqref{eq:family-II-functions} and
\eqref{eq:family-II-sets}, respectively. Define \(\C_{D_{F_i,1}}\) as in
\eqref{eq:defining-set-code}. Then \(\C_{D_{F_i,1}}\) is a two-weight binary linear code with parameters $[2^{n-2}+\left(\frac{2}{n}\right)2^{m-1}-1,\,n-1,\,2^{n-3}+(\left(\frac{2}{n}\right)-1)2^{m-2}]$. Its weight distribution is given in Table \ref{tab:family-III-second-factor}.
\begin{table}[H]
\centering
\caption{The weight distribution of \(\C_{D_{F_i,1}}\) in Theorem \ref{lem:family-II-factors}}
\label{tab:family-III-second-factor}
\begin{tabular}{@{}cc@{}}
\toprule
Weight & Multiplicity\\
\midrule
\(0\) & \(1\)\\
\(2^{n-3}+(\left(\frac{2}{n}\right)-1)2^{m-2}\) & \(2^{2m-1}+2^{m-1}-1/2(\left(\frac{2}{n}\right)+1)\)\\
\(2^{n-3}+(\left(\frac{2}{n}\right)+1)2^{m-2}\) & \(2^{2m-1}-2^{m-1}+1/2(\left(\frac{2}{n}\right)-1)\)\\
\bottomrule
\end{tabular}
\end{table}
\end{theorem}

\begin{proof}
We first consider \(\C_{D_{F_1,1}}\). Specializing
\cite[Theorem~3.15(a) and Table~9]
{MesnagerQianCao2023FurtherProjective} to the present notation yields the desired parameters and weight distributions of  \(\C_{D_{F_1,1}}\).

We next consider \(\C_{D_{F_2,1}}\). From Lemma \ref{lem:trace-slice-sum}, we first shall determine the values of the Walsh transform $W_{F_2}(0,1)$ and $W_{F_2}(0,a)+W_{F_2}(0,a+1)$. From Lemma \ref{lem:2.16}, we have $W_{F_2}(0,1)=\sum_{x\in\F_{2^n}}(-1)^{\Tr_n(F_2(x))}=\sum_{x\in\F_{2^n}}(-1)^{\Tr_n(x^3 +x)}=\left(\frac{2}{n}\right)2^{m+1}.$ Hence, the length of the code \(\C_{D_{F_2,1}}\) is $|D_{F_2,1}|=2^{n-2}+\left(\frac{2}{n}\right)2^{m-1}-1.$

For \(a\in\F_{2^n}\), we have $W_{F_2}(0,a)=\sum_{x\in\F_{2^n}}(-1)^{\Tr_n(aF_2(x))}=\sum_{x\in\F_{2^n}}(-1)^{\Tr_n(ax)+\Tr_n(a)\Tr_n(x^3)}$.
If \(\Tr_n(a)=0\), then
\[
  W_{F_2}(0,a)
  =\sum_{x\in\F_{2^n}}(-1)^{\Tr_n(ax)}
  =
  \begin{cases}
    2^n,&{\rm if}~a=0,\\
    0,&{\rm if}~a\ne0.
  \end{cases}
\]
If \(\Tr_n(a)=1\), then
\[
  W_{F_2}(0,a)
  =\sum_{x\in\F_{2^n}}(-1)^{\Tr_n(ax+x^3)}.
\] Let $Q(x)=\Tr_n(ax+x^3).$ Then the symplectic form of \(Q(x)\) is given by
\begin{align*}
  B_Q(u,v)
  &=Q(u+v)+Q(u)+Q(v)\\
  &=\Tr_n(u^2v+uv^2)\\
  &=\Tr_n\bigl((u^2+u^{2^{n-1}})v\bigr).
\end{align*}
From the definition of the kernel of $B_Q$ given in Lemma \ref{lem:quadratic-sum}, we have
\[
  K_{B_Q}=\{u\in\F_{2^n}:u^2+u^{2^{n-1}}=0\}.
\]By a computation, we obtain \(K_{B_Q}=\{0,1\}\).

Since \(n\) is odd, \(Q(x)=\Tr_n(a)+\Tr_n(1)=0\) for $x\in K_{B_Q}$. Thus, by Lemma~\ref{lem:quadratic-sum}, we have
\[
  W_{F_2}(0,a)=\pm 2^{m+1}.
\]
Therefore,
\begin{equation}
  W_{F_2}(0,a)
  =
  \begin{cases}
    2^n,&{\rm if}~a=0,\\
    0,&{\rm if}~a\ne0\text{ and }\Tr_n(a)=0,\\
    \pm2^{m+1},&{\rm if}~\Tr_n(a)=1.
  \end{cases}
  \label{eq:family-II-F2-Walsh-spectrum}
\end{equation}
Similarly, we also have
\begin{equation}
  W_{F_2}(0,a+1)
  =
  \begin{cases}
    2^n,&{\rm if}~a=1,\\
    0,&{\rm if}~a\ne1\text{ and }\Tr_n(a)=1,\\
    \pm2^{m+1},&{\rm if}~\Tr_n(a)=0.
  \end{cases}
\end{equation}
Note that $W_{F_2}(0,1)=\left(\frac{2}{n}\right)2^{m+1}$. Hence, \begin{equation}
  W_{F_2}(0,a)+W_{F_2}(0,a+1)
  =
  \begin{cases}
    2^n+\left(\frac{2}{n}\right)2^{m+1},&{\rm if}~a=0~{\rm or}~1,\\
    \pm2^{m+1},&{\rm if}~a\neq0,1,
  \end{cases}
\end{equation}
and then $S_{D_{F_2,1}}(a)=\frac{W_{F_2}(0,a)+W_{F_2}(0,a+1)}{4}-1\in\{2^{n-2}+\left(\frac{2}{n}\right) 2^{m-1}-1, \pm 2^{m-1}-1\}.$
It follows from Lemma~\ref{lem:trace-slice-sum} that the Hamming weight of the codeword \(\bc_{D_{F_2,1}}(a)\) in \(\C_{D_{F_2,1}}\) satisfies
\[
  \wt\bigl(\bc_{D_{F_2,1}}(a)\bigr)
  \in\left\{0,2^{n-3}+\left(\left(\frac{2}{n}\right)-1\right)2^{m-2},2^{n-3}+\left(\left(\frac{2}{n}\right)+1\right)2^{m-2}\right\}.
\]
Note that $\wt\bigl(\bc_{D_{F_2,1}}(a)\bigr)=0$ if and only if $a=0$ or $1$. Hence, the dimension of $\C_{D_{F_2,1}}$ is
\(n-1\) by Eq. (\ref{eq:kernel-D}).  The proof for the weight distribution of $\C_{D_{F_2,1}}$  is analogous to that of Theorem \ref{lem:family-I-second-factor}, so we omit the details here.
\end{proof}
\begin{remark}
By comparing with \cite{MesnagerQianCao2023FurtherProjective}, the linear code $\C_{D_{F_2,1}}$ in Theorem \ref{lem:family-II-factors} has the same parameters as that in \cite[Theorem~3.15(a)]
{MesnagerQianCao2023FurtherProjective}, but our linear code $\C_{D_{F_2,1}}$ is obtained by a different 2-to-1 function. Although the binary linear code $\C_{D_{F_1,1}}$ from the function \(F_1\)  has already been investigated in \cite{MesnagerQianCao2023FurtherProjective}, we restate them in Theorem \ref{lem:family-II-factors} to facilitate the subsequent study of the Cartesian-product trace code \(\C_{D_{F_1,1},D_{F_2,1}}\).
\end{remark}

\begin{example}
Let \(m=3\). The code \(\C_{D_{F_i,1}}\) in Theorem~\ref{lem:family-II-factors} is a binary linear code with parameters
\([35,6,16]\). Its weight enumerator is $1+35z^{16}+28z^{20}.$ The code \(\C_{D_{F_i,1}}\) is optimal by the online Database \cite{Grassl2019}.
\end{example}

The following result shows that the two defining sets $D_{F_i,1}~(i=1,2)$ used in the construction are distinct.

\begin{proposition}\label{prop:family-II-images}
Let $m\geq3$ be an integer and $n=2m+1$, and let
\(F_i\) and \(D_{F_i,1}\) (\(i\in\{1,2\}\)) be given by \eqref{eq:family-II-functions} and
\eqref{eq:family-II-sets}, respectively. Then
$
D_{F_1,1}\neq D_{F_2,1}.
$
\end{proposition}

\begin{proof}
For $j\in\{1,m\}$, define
$
Q_j(x)=\operatorname{Tr}_n\!\left(x^{2^j+1}\right).
$ Then we have
$
Q_j(x+1)+Q_j(x)
=\operatorname{Tr}_n\!\left(x^{2^j}+x+1\right)=1
$ since $n$ is odd.
Hence, $Q_j(x+1)=Q_j(x)+1$, and then the map $x\mapsto x+1$ is a bijection
between $Q_j^{-1}(0)$ and $Q_j^{-1}(1)$. Since these two level sets
partition $\mathbb{F}_{2^n}$, each of them has cardinality $2^{n-1}$.

We first establish auxiliary descriptions of the images of $F_1$ and
$F_2$. Since $F_2(x)=x+Q_1(x)$ and $Q_1(x)\in\mathbb{F}_2$,
we have $Q_1(F_2(x))=0$ for every $x$.
Conversely, if $Q_1(y)=0$, then $F_2(y)=y$, and hence
$y\in\operatorname{Im}(F_2)$. Therefore,
\begin{equation}\label{eq:image-F2-aux}
\operatorname{Im}(F_2)=Q_1^{-1}(0).
\end{equation}

To determine the image of $F_1$, put $q=2^m$ and $t=x+1$. Then
$
F_1(x)=t^{2q+2}+t.
$
Since $t^{2q^2}=t$, we have
$$
\begin{aligned}
F_1(x)^{q+1}
&=(t^{2q+1}+t^q)(t^{2q+2}+t)\\
&=t^{4q+3}+t^{3q+2}+t^{2q+2}+t^{q+1}.
\end{aligned}
$$
The identities
$
(t^{4q+3})^q=t^{3q+2}$ and $(t^{q+1})^2=t^{2q+2}
$ show that these four terms cancel in pairs under $\operatorname{Tr}_n$.
Consequently,
$
Q_m(F_1(x))
=\operatorname{Tr}_n\!\left(F_1(x)^{q+1}\right)=0,
$ and thus $\operatorname{Im}(F_1)\subseteq Q_m^{-1}(0)$.
Because $F_1$ is two-to-one, its image has $2^{n-1}$ elements,
which is also the cardinality of $Q_m^{-1}(0)$. It follows that
\begin{equation}\label{eq:image-F1-aux}
\operatorname{Im}(F_1)=Q_m^{-1}(0).
\end{equation}

Now suppose, to the contrary, that $D_{F_1,1}=D_{F_2,1}$.
Using \eqref{eq:image-F2-aux} and \eqref{eq:image-F1-aux}, and
adjoining zero to both defining sets, we obtain
$
Q_m^{-1}(0)\cap H_1=Q_1^{-1}(0)\cap H_1.
$ Thus, $Q_m(h)=0$ if and only if $Q_1(h)=0$ for every
$h\in H_1$. Since $Q_m$ and $Q_1$ take values in $\mathbb{F}_2$,
this implies that $Q_m(h)=Q_1(h)$ for every $h\in H_1$.
%Since $Q_m$ and $Q_1$ take values in $\mathbb{F}_2$, they agree on $H_1$.
For every $x\in\mathbb{F}_{2^n}$, set
$
h=x+\operatorname{Tr}_n(x).
$
Since $n$ is odd, we have
$\operatorname{Tr}_n(h)=\operatorname{Tr}_n(x)+\operatorname{Tr}_n(x)=0$,
and hence $h\in H_1$. Consequently,
$$
Q_m(x)
=Q_m(h)+\operatorname{Tr}_n(x)
=Q_1(h)+\operatorname{Tr}_n(x)
=Q_1(x),
$$
which shows that $Q_m$ and $Q_1$ coincide on all of
$\mathbb{F}_{2^n}$.

For $j\in\{1,m\}$, let $B_j$ denote the symplectic form of the quadratic form $Q_j$, we have
$$
B_j(x,y)=Q_j(x+y)+Q_j(x)+Q_j(y)=\operatorname{Tr}_n\!\left(x^{2^j}y+xy^{2^j}\right).
$$

Since $Q_m=Q_1$, we obtain
$
\operatorname{Tr}_n(x^{2^m}y+xy^{2^m})
=\operatorname{Tr}_n(x^2y+xy^2)~\text{for all }x,y\in\mathbb{F}_{2^n}.
$
Hence,
$$
\operatorname{Tr}_n\!\left(
(x^2+x^{2^{n-1}}+x^{2^m}+x^{2^{m+1}})y
\right)=0
\qquad\text{for all }y\in\mathbb{F}_{2^n},
$$ which implies that $A(x)=x^2+x^{2^{n-1}}+x^{2^m}+x^{2^{m+1}}=0$. As $x$ was arbitrary, the polynomial $A(x)$
vanishes at every element of $\mathbb{F}_{2^n}$, and hence has
$2^n$ distinct roots in $\mathbb{F}_{2^n}$.
However, for $m\geq 3$, $A(x)$ is a nonzero polynomial of degree $2^{n-1}$, so it
cannot have $2^n$ distinct roots. This contradiction proves
that $D_{F_1,1}\neq D_{F_2,1}$.
\end{proof}
\begin{remark}
The two defining sets $D_{F_i,1}~(i=1,2)$  are therefore distinct, although they have the
same cardinality. Their distinctness does not imply that they are
disjoint.
\end{remark}

Theorem \ref{lem:family-II-factors} determines the parameters and weight distributions of the constituent codes $\mathcal{C}_{D_{F_1,1}}$ and $\mathcal{C}_{D_{F_2,1}}$, which enables us to derive the parameters of \(\C_{D_{F_1,1},D_{F_2,1}}\).

\begin{theorem}
\label{thm:family-II}
Let \(m\geq3\) be an integer and \(n=2m+1\). For \(i\in\{1,2\}\), let
\(F_i\) and \(D_{F_i,1}\) be given by \eqref{eq:family-II-functions} and
\eqref{eq:family-II-sets}, respectively. Define \(\C_{D_{F_1,1},D_{F_2,1}}\) as in
\eqref{eq:product-code}. Then \(\C_{D_{F_1,1},D_{F_2,1}}\) is a five-weight binary linear code with parameters $[(2^{n-2}+\left(\frac{2}{n}\right)2^{m-1}-1)^2,\,4m,\,
(2^{n-2}+\left(\frac{2}{n}\right)2^{m-1}-1)
(2^{n-3}+(\left(\frac{2}{n}\right)-1)2^{m-2})]$.
Its weight distribution is given in
Table~\ref{tab:family-II-distribution}.
\begin{table}[H]
\centering
\caption{The weight distribution of
\(\C_{D_{F_1,1},D_{F_2,1}}\) in
Theorem~\ref{thm:family-II}.}
\label{tab:family-II-distribution}
\small
\renewcommand{\arraystretch}{1.12}
\begin{tabular}{@{}lc@{}}
\toprule
Weight & Multiplicity\\
\midrule
\(0\)
  & \(1\)\\
\(2^{2n-5}+(2\left(\frac{2}{n}\right)-1)2^{3m-3}-(\left(\frac{2}{n}\right)+1)2^{2m-3}-(\left(\frac{2}{n}\right)-1)2^{m-2}\)
  & \(2^{2m}+2^m-(\left(\frac{2}{n}\right)+1)\)\\
\(2^{2n-5}+\left(\frac{2}{n}\right)2^{3m-2}-2^{2m-1}-(\left(\frac{2}{n}\right)+1)2^{m-1}\)
  & \((2^{2m-1}-2^{m-1}+\frac{1}{2}(\left(\frac{2}{n}\right)-1))^2\)\\
\(2^{2n-5}+\left(\frac{2}{n}\right)2^{3m-2}-2^{2m-1}-(\left(\frac{2}{n}\right)-1)2^{m-1}\)
  & \((2^{2m-1}+2^{m-1}-\frac{1}{2}(\left(\frac{2}{n}\right)+1))^2\)\\
\(2^{2n-5}+\left(\frac{2}{n}\right)2^{3m-2}-2^{2m-2}-\left(\frac{2}{n}\right)2^{m-1}\)
  & \(2^{4m-1}-3\cdot2^{2m-1}+\left(\frac{2}{n}\right)2^{m}\)\\
\(2^{2n-5}+(2\left(\frac{2}{n}\right)+1)2^{3m-3}+(\left(\frac{2}{n}\right)-1)2^{2m-3}-(\left(\frac{2}{n}\right)+1)2^{m-2}\)
  & \(2^{2m}-2^{m}+(\left(\frac{2}{n}\right)-1)\)\\
\bottomrule
\end{tabular}
\end{table}
\end{theorem}

\begin{proof} Combining Theorem \ref{lem:family-II-factors} with an argument analogous to the proof of Theorem \ref{thm:family-I} yields the desired result, we therefore omit the details.
\end{proof}

\begin{example}
\label{ex:family-II-m3}
Let \(m=3\). The code
\(\C_{D_{F_1,1},D_{F_2,1}}\) in Theorem~\ref{thm:family-II} is a binary linear code with parameters
\([1225,12,560]\). Its weight enumerator is $
  1+70z^{560}+784z^{600}+1225z^{608}
   +1960z^{620}+56z^{700}.$
\end{example}

\subsection{The case \(n=3m\)}
\label{sec:family-iii}

The following binary linear code is derived from two-to-one functions
in Lemmas~\ref{lem:two-to-one-cubic}
and~\ref{lem:two-to-one-cubic-trace}.

Let \(n=3m\) and \(m\geq3\) be an integer satisfying \(m\not\equiv1\pmod3\). Fix \(c\in \F_{2^m}\setminus\{0,1\}\) and
\(\theta\in \F_{2^n}\setminus\F_2\), and define
\begin{equation}
 \begin{aligned}
 F_1(x)&=x^{2^{2m}+1}+x^{2^{m+1}}+x^{2^m+1}+x,\\
 F_2(x)&=cx+\Tr_m^n\left(x^{2^m+1}+x^{2^{2m-1}+2^{m-1}}\right),\\
 F_3(x)&=cx+\Tr_m^n\left(x^{2^{2m-1}+2^{m-1}}
                         +x^{2^{2m-2}+2^{m-2}}\right).
 \end{aligned}
 \label{eq:family-iii-functions}
\end{equation}
From Lemmas~\ref{lem:two-to-one-cubic} and \ref{lem:two-to-one-cubic-trace}, we know that \(F_i(x)~(i=1,2,3)\) is two-to-one, and
\(F_i(0)=0\). Note that $\Tr_n(F_1(x))=0$.  Hence \(\operatorname{Im}(F_1)\subseteq H_1=\{y\in \F_{2^n}: \Tr_n(y)=0\}\). Since \(F_1\) is
two-to-one, both sets have \(2^{n-1}\) elements, and we get
\(\operatorname{Im}(F_1)=H_1\).
Let \(D_{F_i}=\operatorname{Im}(F_i)\setminus\{0\}\).
Define
\begin{equation}
  D_{F_1,\theta}
  =\{y\in D_{F_1}:\Tr_n(\theta y)=0\}
  =(H_1\cap H_\theta)\setminus\{0\},
  \label{eq:family-iii-first-set}
\end{equation}
and, for \(i\in\{2,3\}\), define
\begin{equation}
  D_{F_i,1}
  =\{y\in D_{F_i}:
      \Tr_n(y)=0\}.
  \label{eq:family-iii-other-sets}
\end{equation}

Next, we present a family of one-weight and a family of three-weight binary linear codes from the 2-to-1 functions listed in (\ref{eq:family-iii-functions}).
 \begin{theorem}
 \label{lem:family-iii-first-factor}
 Let \(n=3m\) and \(m\geq3\) be an integer with \(m\not\equiv1\pmod3\). Let \(F_1\) and \(D_{F_1,\theta}\) be given by
 \eqref{eq:family-iii-functions} and \eqref{eq:family-iii-first-set}, respectively. Define
 \(\C_{D_{F_1,\theta}}\) as in \eqref{eq:defining-set-code}. Then
 \(\C_{D_{F_1,\theta}}\) is a one-weight  binary linear code with parameter $[2^{n-2}-1,\,n-2,\,2^{n-3}]$
and weight enumerator $1+(2^{n-2}-1)z^{2^{n-3}}$.
\end{theorem}

\begin{proof}
To prove this theorem, we can proceed similarly as for Theorem \ref{lem:family-I-first-factor}. The proof is
therefore omitted.
\end{proof}
\begin{example}
Let \(m=3\). The code
\(\C_{D_{F_1,\theta}}\) in Theorem~\ref{lem:family-iii-first-factor} is a binary linear code with parameters
\([127,7,64]\). Its weight enumerator is $
  1+127z^{64}.$ The code \(\C_{D_{F_1,\theta}}\) is optimal by the online Database \cite{Grassl2019}.
\end{example}

 \begin{theorem}
 \label{lem:family-iii-second-factors}
 Let \(n=3m\) and \(m\geq3\) be an integer with \(m\not\equiv1\pmod3\). For \(i\in\{2,3\}\), let \(F_i\) and \(D_{F_i,1}\) be given by
 \eqref{eq:family-iii-functions} and
 \eqref{eq:family-iii-other-sets}, respectively.
 Define \(\C_{D_{F_i,1}}\) as in \eqref{eq:defining-set-code}.
 Then
 \(\C_{D_{F_i,1}}\) is a three-weight binary linear code with parameters $[2^{n-2}-1,\,n-1,\,
    2^{3m-3}-2^{2m-3}].$
Its weight distribution is given in
Table~\ref{tab:family-iii-second-factors}.
\begin{table}[H]
\centering
\caption{The weight distribution of \(\C_{D_{F_i,1}}\) in Theorem \ref{lem:family-iii-second-factors}}
\label{tab:family-iii-second-factors}
\begin{tabular}{@{}cc@{}}
\toprule
Weight & Multiplicity\\
\midrule
\(0\) & \(1\)\\
\(2^{n-3}-2^{2m-3}\) & \(2^{2m-1}+2^{m-1}\)\\
\(2^{n-3}\) & \(2^{n-1}-2^{2m}-1\)\\
\(2^{n-3}+2^{2m-3}\) & \(2^{2m-1}-2^{m-1}\)\\
\bottomrule
\end{tabular}
\end{table}
\end{theorem}
\begin{proof} To avoid redundant arguments, we present the proof only for determining the parameters and weight distribution of the  code \(\C_{D_{F_2,1}}\). The corresponding proof for \(\C_{D_{F_3,1}}\) is analogous and thus omitted.

From Lemma \ref{lem:trace-slice-sum}, we first shall determine the values of the Walsh transform $W_{F_2}(0,1)$ and $W_{F_2}(0,a)+W_{F_2}(0,a+1)$.   Write $S(x)=x^{2^m+1}+x^{2^{2m-1}+2^{m-1}}$, so that
$\Tr_n(F_2(x))=\Tr_n(cx)+\Tr_n\big(\Tr_m^n(S(x))\big)$.
Since $\Tr_m^n(S(x))\in\mathbb{F}_{2^m}$ and $\Tr_n(z)=\Tr_m(\Tr_m^n(z))=\Tr_m(3z)=\Tr_m(z)$ for
$z\in\mathbb{F}_{2^m}$, we have
\[
\Tr_n\big(\Tr_m^n(S(x))\big)=\Tr_m\big(\Tr_m^n(S(x))\big)=\Tr_n(S(x)).
\] Note that $\Tr_n(x^{2^{2m-1}+2^{m-1}})=\Tr_n(x^{2^m+1})$. Hence,
$\Tr_n(S(x))=2\,\Tr_n\big(x^{2^m+1}\big)=0$, and $W_{F_2}(0,1)=\sum_{x\in\F_{2^n}}(-1)^{\Tr_n(F_2(x))}=\sum_{x\in\F_{2^n}}(-1)^{\Tr_n(cx)}=0$ by $c\in \F_{2^m}\setminus\{0,1\}$ . Using a similar argument, we obtain \(W_{F_3}(0,1)=0\). Therefore, the length of the code \(\C_{D_{F_i,1}}\) is $|D_{F_i,1}|=2^{n-2}-1.$

For $a\in \F_{2^n}$,\begin{eqnarray*}
                      W_{F_2}(0,a) &=& \sum_{x\in\F_{2^n}}(-1)^{\Tr_n(aF_2(x))} \\
                      &=& \sum_{x\in\F_{2^n}}(-1)^{\Tr_n\bigl(acx+\Tr_m^n(a)(x^{2^m+1}+x^{2^{2m-1}+2^{m-1}})\bigl)} \\
                      &=&\sum_{x\in\F_{2^n}}(-1)^{\Tr_n\bigl(acx+Ax^{2^m+1}\bigl)},
                    \end{eqnarray*}where $A=\Tr_m^n(a)+(\Tr_m^n(a))^2.$
If $A=0$, i.e., $\Tr_m^n(a)=0$ or $1$, then \[
  W_{F_2}(0,a)
  =\sum_{x\in\F_{2^n}}(-1)^{\Tr_n(acx)}
  =
  \begin{cases}
    2^n,&{\rm if}~a=0,\\
    0,&{\rm if}~a\ne0.
  \end{cases}
\]
If $A\neq0$, we let $Q(x)=\Tr_n\bigl(acx+Ax^{2^m+1}\bigl)$. Then the symplectic form of $Q(x)$ is given by
\begin{align*}
  B_Q(u,v)
  &=Q(u+v)+Q(u)+Q(v)\\
  &=\Tr_n(A(u^{2^m}v+v^{2^m}u))\\
  &=\Tr_n\bigl(A(u^{2^{2m}}+u^{2^m})v\bigr).
\end{align*}
From the definition of the kernel of $B_Q$ given in Lemma \ref{lem:quadratic-sum}, we have
\[
  K_{B_Q}=\{u\in\F_{2^n}:A(u^{2^{2m}}+u^{2^m})=0\}=\F_{2^m}.
\]
For $u_0\in K_{B_Q}=\F_{2^m}$, \begin{eqnarray*}
                                 Q(u_0) &=& \Tr_n\bigl(acu_0+Au_0^{2^m+1}\bigl) \\
                                  &=& \Tr_m\bigl(\Tr_m^n(acu_0+Au_0^{2^m+1})\bigl)  \\
                                  &=&\Tr_m\bigl(\Tr_m^n(a)cu_0+Au_0^2\bigl)    \\
                                  &=&\Tr_m\bigl((\Tr_m^n(a)c+A^{2^{m-1}})u_0\bigl).
                               \end{eqnarray*}
Applying Lemma~\ref{lem:quadratic-sum}, we have \[W_{F_2}(0,a)
  =
  \begin{cases}
    \pm2^{2m},&{\rm if}~\Tr_m^n(a)c=A^{2^{m-1}},\\
    0,&{\rm otherwise}.
  \end{cases}
\]
%there must exist some $a\in \F_{2^n}$ and $\Tr_m^n(a)\neq 0,1$ such that
%$Q(x)=0$ for every $x\in K_{B_Q}=\F_{2^m}$ only if $a$ satisfies $\Tr_m^n(a)^{2^{m-1}}+(c+1)\Tr_m^n(a)=0$. Applying Lemma~\ref{lem:quadratic-sum}, we have $W_{F_2}(0,a)\in\{0,\pm 2^{2m}\}$.

By using a similar argument, we also obtain the value of $W_{F_2}(0,a+1)$: If $A=0$, we have
\[W_{F_2}(0,a+1)
  =\sum_{x\in\F_{2^n}}(-1)^{\Tr_n((1+a)cx)}
  =
  \begin{cases}
    2^n,&{\rm if}~a=1,\\
    0,&{\rm if}~a\ne1.
  \end{cases}
\]
If $A\neq 0$, then
\[W_{F_2}(0,a+1)
  =
  \begin{cases}
    \pm2^{2m},&{\rm if}~(1+\Tr_m^n(a))c=A^{2^{m-1}},\\
    0,&{\rm otherwise}.
  \end{cases}
\]
Hence, \[W_{F_2}(0,a)+W_{F_2}(0,a+1)
  =
  \begin{cases}
  2^n,& {\rm if}~a=0~{\rm or}~1,\\
    \pm2^{2m},&{\rm if}~A\neq 0~{\rm and}~\varepsilon c=A^{2^{m-1}}, \varepsilon\in \{\Tr_m^n(a),1+\Tr_m^n(a)\},\\
    0,&{\rm otherwise}.
  \end{cases}
\]
It follows from Lemma~\ref{lem:trace-slice-sum} that
\[
  \wt\bigl(\bc_{D_{F_2,1}}(a)\bigr)
  =2^{n-3}-\frac{W_{F_2}(0,a)+W_{F_2}(0,a+1)}8\in \{0, 2^{n-3}\pm2^{2m-3}, 2^{n-3}\}.
\]
Note that $\wt\bigl(\bc_{D_{F_2,1}}(a)\bigr)=0$ if and only if $a=0$ or $1$. Hence, the dimension of $\C_{D_{F_2,1}}$ is
\(n-1\) by Eq. (\ref{eq:kernel-D}).  The proof for the weight distribution of $\C_{D_{F_2,1}}$  is analogous to that of Theorem \ref{lem:family-I-second-factor}, so we omit the details here.
\end{proof}

\begin{example}
Let \(m=3\). The code
\(\C_{D_{F_2,1}}\) in Theorem~\ref{lem:family-iii-second-factors} is a binary linear code with parameters
\([127,8,56]\). Its weight enumerator is $
  1+36z^{56}+191z^{64}+28z^{72}.$
\end{example}

\begin{remark}\label{re3.19}
The defining sets \(D_{F_1,\theta}\) and \(D_{F_i,1}\) are distinct.
Indeed, their equality would imply
$\mathcal{C}_{D_{F_1,\theta}}=\mathcal{C}_{D_{F_i,1}}$, whereas
Theorems \ref{lem:family-iii-first-factor}
 and~\ref{lem:family-iii-second-factors} show that these codes have dimensions $n-2$ and
$n-1$, respectively.
\end{remark}

 %{\color{red}\begin{corollary}
% \label{cor:family-iii-distinct-sets}
% Let \(m\geq3\) be an integer with \(m\not\equiv1\pmod3\),  set
 %\(q=2^m\) and \(n=3m\). Let \(F_1,F_2,F_3\) be given by
 %\eqref{eq:family-iii-functions}, and let \(D_{F_1,\theta}\) be given by
% \eqref{eq:family-iii-first-set} and \(D_{F_2,1},D_{F_3,1}\) by
 %\eqref{eq:family-iii-other-sets}. Then
% \(D_{F_1,\theta}\ne D_{F_2,1}\) and
 %\(D_{F_1,\theta}\ne D_{F_3,1}\).
 %\end{corollary}

% \begin{proof}
% For \(i\in\{2,3\}\), suppose that
% \(D_{F_1,\theta}=D_{F_i,1}\). Then the corresponding defining-set
% codes coincide. However, Lemmas~\ref{lem:family-iii-first-factor}
% and~\ref{lem:family-iii-second-factors} give
% \[
%  \dim\C_{D_{F_1,\theta}}=n-2,
%  \qquad
 % \dim\C_{D_{F_i,1}}=n-1,
 %\]
% a contradiction. Therefore
 %\(D_{F_1,\theta}\ne D_{F_i,1}\).
 %\end{proof}}
Armed with the parameters and weight distributions of the constituent codes \(\C_{D_{F_1,\theta}}\) and \(\C_{D_{F_i,1}}\) established in Theorems \ref{lem:family-iii-first-factor} and \ref{lem:family-iii-second-factors}, respectively, we now determine the parameters of \(\C_{D_{F_1,\theta},D_{F_i,1}}\).
\begin{theorem}
\label{thm:family-iii}
Let \(n=3m\) and \(m\geq3\) be an integer satisfying \(m\not\equiv1\pmod3\). Let
\(\theta\in\F_{2^n}\setminus\F_2\). Let
\(F_1,F_2,F_3\) be given by \eqref{eq:family-iii-functions}, and let \(D_{F_1,\theta}\) and \(D_{F_i,1}~(i=2,3)\) be given by \eqref{eq:family-iii-first-set} and \eqref{eq:family-iii-other-sets}, respectively.
Define
\(\C_{D_{F_1,\theta},D_{F_i,1}}\) as in
\eqref{eq:product-code}. Then \(\C_{D_{F_1,\theta},D_{F_i,1}}\) is a six-weight binary linear code with parameters$
 \left[
  (2^{n-2}-1)^2,\,2n-3,\,
  (2^{n-2}-1)(2^{n-3}-2^{2m-3})
 \right].$
Its weight distribution is given in
Table~\ref{tab:family-iii-distribution}.
\begin{table}[H]
\centering
\caption{The weight distribution of
 \(\C_{D_{F_1,\theta},D_{F_i,1}}\)  in
 Theorem~\ref{thm:family-iii}.}
\label{tab:family-iii-distribution}
\small
\renewcommand{\arraystretch}{1.12}
\begin{tabular}{@{}lc@{}}
\toprule
Weight & Multiplicity \\
\midrule
\(0\) & \(1\) \\
\((2^{n-2}-1)(2^{n-3}-2^{2m-3})\)
  & \(2^{2m-1}+2^{m-1}\) \\
\(2^{2n-5}-2^{n-2}-2^{2m-3}\)
  & \((2^{n-2}-1)(2^{2m-1}-2^{m-1})\) \\
\(2^{2n-5}-2^{n-2}\)
  & \((2^{n-2}-1)(2^{n-1}-2^{2m}-1)\) \\
\(2^{2n-5}-2^{n-2}+2^{2m-3}\)
  & \((2^{n-2}-1)(2^{2m-1}+2^{m-1})\) \\
\(2^{2n-5}-2^{n-3}\)
  & \(3\cdot2^{n-2}-2^{2m}-2\) \\
\((2^{n-2}-1)(2^{n-3}+2^{2m-3})\)
  & \(2^{2m-1}-2^{m-1}\) \\
\bottomrule
\end{tabular}
\end{table}
\end{theorem}

\begin{proof}The desired result follows from Theorems \ref{lem:family-iii-first-factor} and \ref{lem:family-iii-second-factors} by an argument similar to that used in the proof of Theorem \ref{thm:family-I}, so we omit  the details.
\end{proof}

 \begin{example}
 \label{ex:family-iii-m3}
 Let \(m=3\). For either
 \(i\in\{2,3\}\), any \(c\in\F_8\setminus\{0,1\}\), and any
 \(\theta\in\F_{2^9}\setminus\F_2\), the code
\(\C_{D_{F_1,\theta},D_{F_i,1}}\) in Theorem~\ref{thm:family-iii} is a binary linear code with parameters
\([16129,15,7112]\). Its weight enumerator is $
 1+36z^{7112}+3556z^{8056}+24257z^{8064}
 +4572z^{8072}+318z^{8128}+28z^{9144}.$
\end{example}

 \begin{remark}
 The codes \(\C_{D_{F_1,\theta},D_{F_2,1}}\) and
 \(\C_{D_{F_1,\theta},D_{F_3,1}}\) have the same form of parameters and weight
distributions by Theorem~\ref{thm:family-iii}. These coincidences alone are insufficient to settle the question of whether the two codes are equivalent.
\end{remark}
\subsection{The case \(n=km\)}
\label{sec:famIV}

The following binary linear code is derived from two-to-one functions
in Lemma~\ref{lem:two-to-one-relative-trace}.

Let \(m\) be a positive integer satisfying
\(m\equiv3\pmod6\), and \(n=km\)~(\(k\in\{3,5\}\)). Define
\begin{equation}
  \begin{aligned}
  F_1(x)&=x+\Tr_k^n(x^6),\\
  F_2(x)&=x+\Tr_k^n(x^{2^{k+1}+4}).
  \end{aligned}
  \label{eq:famIV-functions}
\end{equation}
Note that \(F_1\) and \(F_2\) are two-to-one, and
\(F_1(0)=F_2(0)=0\).
For \(i\in\{1,2\}\), put \(D_{F_i}=\operatorname{Im}(F_i)\setminus\{0\}\)
and define
\begin{equation}
  D_{F_i,1}
  =\{y\in D_{F_i}:\Tr_n(y)=0\}.
  \label{eq:famIV-sets}
\end{equation}

Next, we present a family of two-weight binary linear codes
from the 2-to-1 functions listed in (\ref{eq:famIV-functions}).
\begin{theorem}
\label{lem:famIV-constituents}
Let \(n=km~(k\in \{3,5\})\) and \(m\) be a positive integer with
\(m\equiv3\pmod6\). For \(i\in\{1,2\}\), let
\(F_i\) and \(D_{F_i,1}\) be given by \eqref{eq:famIV-functions} and
\eqref{eq:famIV-sets}, respectively.
Define \(\C_{D_{F_i,1}}\) as in \eqref{eq:defining-set-code}.
Then
\(\C_{D_{F_i,1}}\) is a two-weight binary linear code with parameters $[
    2^{n-2}+\left(\frac{2}{n}\right)2^{\frac{n-3}{2}}-1,\,
    n-1,\,
    2^{n-3}+(\left(\frac{2}{n}\right)-1)2^{\frac{n-5}{2}}
  ]$.
Its weight distribution is given in
Table~\ref{tab:famIV-constituents}.
\begin{table}[H]
\centering
\caption{The weight distribution of \(\C_{D_{F_i,1}}\) in Theorem \ref{lem:famIV-constituents}}
\label{tab:famIV-constituents}
\small
\renewcommand{\arraystretch}{1.12}
\begin{tabular}{@{}cc@{}}
\toprule
Weight & Multiplicity\\
\midrule
\(0\) & \(1\)\\
\(2^{n-3}+(\left(\frac{2}{n}\right)-1)2^{\frac{n-5}{2}}\)
  & \(2^{n-2}+2^{\frac{n-3}{2}}-\frac{1}{2}(\left(\frac{2}{n}\right)+1)\)\\
\(2^{n-3}+(\left(\frac{2}{n}\right)+1)2^{\frac{n-5}{2}}\)
  & \(2^{n-2}-2^{\frac{n-3}{2}}+\frac{1}{2}(\left(\frac{2}{n}\right)-1)\)\\
  \midrule
\end{tabular}
\end{table}
\end{theorem}
\begin{proof} First of all, we shall determine the values of the Walsh transform $W_{F_i}(0,1)$ and $W_{F_i}(0,a)+W_{F_i}(0,a+1)$ from Lemma \ref{lem:trace-slice-sum}. Let  \(d_1=6\) and \(d_2=2^{k+1}+4\). Note that $d_i$ can be written as $d_i=2^t(2^j+1)$ with $(t,j)\in \{(1,1),(2,k-1)\}$. Then $\Tr_n(x^{d_i})=\Tr_n(x^{2^j+1})$, and then $W_{F_i}(0,1)=\sum_{x\in\F_{2^n}}(-1)^{\Tr_n(F_i(x))}=\sum_{x\in\F_{2^n}}(-1)^{\Tr_n(x+\Tr_k^n(x^{d_i}))}=\sum_{x\in\F_{2^n}}(-1)^{\Tr_n(x+x^{d_i})}=\sum_{x\in\F_{2^n}}(-1)^{\Tr_n(x+x^{2^j+1})}=\left(\frac{2}{n}\right)2^{\frac{n+1}{2}}$ by Lemma \ref{lem:2.16}. Hence, the length of the code \(\C_{D_{F_i,1}}\) is $|D_{F_i,1}|=2^{n-2}+\left(\frac{2}{n}\right)2^{\frac{n-3}{2}}-1.$

Note that $\Tr_n\bigl(a\Tr_k^n(x^{d_i})\bigr)=\Tr_k\!\left(\Tr_k^n\bigl(a\Tr_k^n(x^{d_i})\bigr)\right)=\Tr_k\!\left(\Tr_k^n(x^{d_i})\Tr_k^n(a)\right)
  =\Tr_k\!\left(A\Tr_k^n(x^{d_i})\right)
  =\Tr_k\!\left(\Tr_k^n(Ax^{d_i})\right)
  =\Tr_n(Ax^{d_i}),$ where $A=\Tr_k^n(a)$ Hence, for \(a\in\F_{2^n}\),
\[
  \begin{aligned}
  W_{F_i}(0,a)
  &=\sum_{x\in\F_{2^n}}(-1)^{\Tr_n(aF_i(x))}\\
  &=\sum_{x\in\F_{2^n}}
    (-1)^{\Tr_n(ax+a\Tr_k^n(x^{d_i}))}\\
    &=\sum_{x\in\F_{2^n}}
    (-1)^{\Tr_n(ax+Ax^{d_i})}.
  \end{aligned}
\]
If \(A=0\), then
\[
  W_{F_i}(0,a)=
  \begin{cases}
    2^n,&a=0,\\
    0,&a\ne0.
  \end{cases}
\]
If \(A\ne0\), then $W_{F_i}(0,a)=\sum_{x\in\F_{2^n}}
    (-1)^{\Tr_n(ax+Ax^{d_i})}=\sum_{x\in\F_{2^n}}
    (-1)^{\Tr_n(ax+A^{2^{k-t}}x^{2^j+1})}$, where $(t,j)\in \{(1,1),(2,k-1)\}$.
Let $Q(x)=\Tr_n(ax+Tx^{2^j+1})$, where $T=A^{2^{k-t}}$. Then the symplectic form of $Q(x)$ is given by
\begin{align*}
  B_Q(u,v)
  &=Q(u+v)+Q(u)+Q(v)\\
  &=\Tr_n(T(u^{2^j}v+v^{2^j}u))\\
  &=\Tr_n\bigl((Tu^{2^{j}}+(Tu)^{2^{n-j}})v\bigr).
\end{align*}
From the definition of the kernel of $B_Q$ given in Lemma \ref{lem:quadratic-sum}, we have
\[
  K_{B_Q}=\{u\in\F_{2^n}:Tu^{2^{j}}+(Tu)^{2^{n-j}}=0\}.
\]

 Thus, $u\in K_{B_Q}$ if and only if
\begin{equation}\label{eq:kernel}
Tu^{2^j}=(Tu)^{2^{n-j}}.
\end{equation}
Raising both sides of \eqref{eq:kernel} to the $2^j$-th power and using
$(Tu)^{2^n}=Tu$, we obtain
\begin{equation}\label{eq:kernel2}
T^{2^j}u^{2^{2j}}=Tu,
\end{equation}
which is equivalent to \eqref{eq:kernel} because the Frobenius map
$x\mapsto x^{2^j}$ is an automorphism of $\mathbb{F}_{2^n}$. Hence, every
nonzero $u\in K_{B_Q}$ satisfies
\begin{equation}\label{eq:kernel3}
u^{2^{2j}-1}=T^{\,1-2^j}.
\end{equation}

\emph{Case 1: $j=1$.} Then \eqref{eq:kernel3} reads $u^3=T^{-1}$, which has a unique solution
$u_0\in\mathbb{F}_{2^n}^*$ by $\gcd(3,2^n-1)=1$.

\emph{Case 2: $j=k-1$.} Then \eqref{eq:kernel3} reads
$u^{2^{2k-2}-1}=T^{\,1-2^{k-1}}$.
Since $
\gcd\big(2^{2k-2}-1,\,2^{n}-1\big)
=2^{\gcd(2k-2,\,n)}-1
=2^{\gcd(k-1,\,n)}-1=1,$ which implies that \eqref{eq:kernel3} has a unique solution $u_0\in\mathbb{F}_{2^n}^*$.

In both cases $K_{B_Q}=\{0,u_0\}$. Moreover, we also obtain $Tu_0^{2^j+1}=1$ by Eq. \eqref{eq:kernel3} and $(2^j-1,2^n-1)=1$. Moreover, the uniqueness of the nonzero solution implies $u_0\in \F_{2^k}$. From $Tu_0^{2^j+1}=A^{2^{k-t}}u_0^{2^j+1}=1$, we have $u_0=A^{-\frac{1}{6}}$ for $(t,j)\in \{(1,1),(2,k-1)\}$.

For $u_0\in K_{B_Q}$, we have  $Q(u_0)=\Tr_n(au_0+Tu_0^{2^j+1})=\Tr_n(au_0)+1=\Tr_k(u_0\Tr_k^n(a))+1=\Tr_k(A^{\frac{5}{6}})+1.$
Applying Lemma~\ref{lem:quadratic-sum}, we have \[W_{F_i}(0,a)
  =
  \begin{cases}
    \pm2^{\frac{n+1}{2}},&{\rm if}~\Tr_k(A^{\frac{5}{6}})=1,\\
    0,&{\rm otherwise}.
  \end{cases}
\]

By using a similar argument, we also obtain the value of $W_{F_i}(0,a+1)$: If $A=1$, we have
\[W_{F_i}(0,a+1)
  =\sum_{x\in\F_{2^n}}(-1)^{\Tr_n((1+a)x)}
  =
  \begin{cases}
    2^n,&{\rm if}~a=1,\\
    0,&{\rm if}~a\ne1.
  \end{cases}
\]
If $A\neq 1$, then
\[W_{F_i}(0,a+1)
  =
  \begin{cases}
    \pm2^{\frac{n+1}{2}},&{\rm if}~\Tr_k((1+A)^{\frac{5}{6}})=1,\\
    0,&{\rm otherwise}.
  \end{cases}
\]
Note that $W_{F_i}(0,1)=\left(\frac{2}{n}\right)2^{\frac{n+1}{2}}.$ Hence, \[W_{F_i}(0,a)+W_{F_i}(0,a+1)
  =
  \begin{cases}
  2^n+\left(\frac{2}{n}\right)2^{\frac{n+1}{2}},& {\rm if}~a=0~{\rm or}~1,\\
    \pm2^{\frac{n+1}{2}},&{\rm otherwise}.
  \end{cases}
\]
It follows from Lemma~\ref{lem:trace-slice-sum} that
\[
  \wt\bigl(\bc_{D_{F_i,1}}(a)\bigr)
  \in \left\{0, 2^{n-3}+\left(\left(\frac{2}{n}\right)\pm 1\right)2^{\frac{n-5}{2}}\right\}.
\]
Note that $\wt\bigl(\bc_{D_{F_i,1}}(a)\bigr)=0$ if and only if $a=0$ or $1$. Hence, the dimension of $\C_{D_{F_i,1}}$ is
\(n-1\) by Eq. (\ref{eq:kernel-D}).  The proof for the weight distribution of $\C_{D_{F_i,1}}$  is analogous to that of Theorem \ref{lem:family-I-second-factor}, so we omit the details here.
\end{proof}

\begin{example}
Let \(m=3\) and $k=3$. The code
\(\C_{D_{F_i,1}}\) in Theorem~\ref{lem:famIV-constituents} is a binary linear code with parameters
\([135, 8, 64]\). Its weight enumerator is $
  1+135z^{64}+120z^{72}.$ The code \(\C_{D_{F_i,1}}\) is almost optimal in the sense that the minimum distance
of the optimal binary linear code with the length 135 and the
dimension 8 is 65 by the online Database \cite{Grassl2019}.
\end{example}
\begin{proposition}
\label{prop:famIV-distinct-sets}
Let \(k\in\{3,5\}\) and let \(m\) be a positive integer with
\(m\equiv3\pmod6\). Set \(q=2^k\) and \(n=km\).
For \(i\in\{1,2\}\), let \(F_i\) be given by \eqref{eq:famIV-functions}
and \(D_{F_i,1}\) by \eqref{eq:famIV-sets}.
Then
\(D_{F_1,1}\ne D_{F_2,1}\).
\end{proposition}

\begin{proof}
Write \(m=3t\) with \(t\) odd, and
\(\F_{q^3}\) is a subfield of \(\F_{2^n}\). For \(z\in\F_{q^3}\),
\begin{equation}
  \Tr_k^n(z)=t\Tr_k^{3k}(z)=\Tr_k^{3k}(z).
  \label{eq:famIV-trace-restriction}
\end{equation}

Let $d_1=6$ and $d_2=2q+4$. Suppose that $y\in\mathbb{F}_{q^3}$
and $F_i(x)=y$ for some $x\in\mathbb{F}_{2^n}$. Since
$
F_i(x)=x+\operatorname{Tr}_k^n(x^{d_i}),$
we obtain
$
x=y+\operatorname{Tr}_k^n(x^{d_i})\in\mathbb{F}_{q^3}.
$
Thus, every preimage of $y$ under $F_i$ already belongs to
$\mathbb{F}_{q^3}$. Moreover,
$u=x+y=\operatorname{Tr}_k^n(x^{d_i})\in\mathbb{F}_q$.
Consequently, for $y\in\mathbb{F}_{q^3}$,
$$
y\in\operatorname{Im}(F_i)
\quad\Longleftrightarrow\quad
u+\operatorname{Tr}_k^{3k}\bigl((y+u)^{d_i}\bigr)=0
\quad\text{for some }u\in\mathbb{F}_q.
$$
Expanding $(y+u)^{d_i}$ by using (\ref{eq:famIV-trace-restriction}), this condition becomes
\begin{equation}\label{eq:famIV-subfield-membership}
u^6+\operatorname{Tr}_k^{3k}(y^2)u^4
+\operatorname{Tr}_k^{3k}(y^4)u^2
+u+\operatorname{Tr}_k^{3k}(y^{d_i})=0
\end{equation}
for some $u\in\mathbb{F}_q$. For $d_1=6$, the expansion follows
directly from
$
(y+u)^6=(y^2+u^2)(y^4+u^4).
$
For $d_2=2q+4$, we additionally use
$
\operatorname{Tr}_k^{3k}(y^{2q})
=\operatorname{Tr}_k^{3k}(y^2).
$

For each value of \(k\), the following table gives an element of
\(D_{F_1,1}\setminus D_{F_2,1}\). In each row, \(g\) is the primitive
element defined by the displayed polynomial and
\(\omega=g^{(q^3-1)/(q-1)}\), so \(\omega\) generates \(\F_q^*\). Evaluating the left-hand side of (\ref{eq:famIV-subfield-membership}) for every
$u\in\mathbb{F}_q$ gives the following complete lists of solutions:
\begin{equation*}
\begin{array}{@{}cclll@{}}
\toprule
k & \text{primitive polynomial for }\F_{2^{3k}}
  & y & \text{\(F_1\)-solutions \(u\)}
  & \text{\(F_2\)-solutions \(u\)}\\
\midrule
3 & X^9+X^4+1 & g^3 & \omega^2,\ \omega^6 & \text{none}\\
5 & X^{15}+X^5+X^4+X^2+1
  & g^5 & \omega^3,\ \omega^8 & \text{none}\\
\bottomrule
\end{array}
\end{equation*}
Thus, in both cases, $y\in\operatorname{Im}(F_1)$ but
$y\notin\operatorname{Im}(F_2)$.

It remains to verify the trace-zero condition. Direct computation in
the two displayed representations gives
$
\operatorname{Tr}_{3k}(y)=0.
$
Since $t$ is odd and $y\in\mathbb{F}_{q^3}$, we have
$\operatorname{Tr}_{3k}^n(y)=ty=y$. Therefore,
$$
\operatorname{Tr}_n(y)
=\operatorname{Tr}_{3k}\!\left(\operatorname{Tr}_{3k}^n(y)\right)
=\operatorname{Tr}_{3k}(ty)
=t\operatorname{Tr}_{3k}(y)=0.
$$
As $y\neq0$, this shows that $y$ satisfies the defining trace
condition. Consequently, for each $k$ and every admissible $m$,
the corresponding element $y$ belongs to
$D_{F_1,1}\setminus D_{F_2,1}$. Hence,
$D_{F_1,1}\neq D_{F_2,1}$.
\end{proof}
Building on Theorem \ref{lem:famIV-constituents}, which characterizes the parameters and weight distributions of the constituent codes \(\C_{D_{F_1,1}}\) and \(\C_{D_{F_2,1}}\), we now determine the parameters of \(\C_{D_{F_1,1},D_{F_2,1}}\).
\begin{theorem}
\label{thm:famIV-zero}
Let \(n=km~(k\in \{3,5\})\) and \(m\) be a positive integer with \(m\equiv3\pmod6\).  For \(i\in\{1,2\}\), let
\(F_i\) and \(D_{F_i,1}\) be given by \eqref{eq:famIV-functions}
and \eqref{eq:famIV-sets}, respectively. Define \(\C_{D_{F_1,1},D_{F_2,1}}\) as in
\eqref{eq:product-code}. Then \(\C_{D_{F_1,1},D_{F_2,1}}\) is a  five-weight binary linear code with parameters
$[(2^{n-2}+\left(\frac{2}{n}\right)2^{\frac{n-3}{2}}-1)^2,\,
2n-2,\, 2^{2n-5}+(2\left(\frac{2}{n}\right)-1)2^{\frac{3n-9}{2}}-(\left(\frac{2}{n}\right)+1)2^{n-4}-(\left(\frac{2}{n}\right)-1)2^{\frac{n-5}{2}}
]$.
Its weight distribution is given in
Table~\ref{tab:famIV-zero-distribution}.
\begin{table}[H]
\centering
\caption{The weight distribution of
\(\C_{D_{F_1,1},D_{F_2,1}}\) in Theorem~\ref{thm:famIV-zero}.}
\label{tab:famIV-zero-distribution}
\small
\renewcommand{\arraystretch}{1.12}
\begin{tabular}{@{}lc@{}}
\toprule
Weight & Multiplicity\\
\midrule
\(0\)
 & \(1\)\\
\(2^{2n-5}+(2\left(\frac{2}{n}\right)-1)2^{\frac{3n-9}{2}}-(\left(\frac{2}{n}\right)+1)2^{n-4}-(\left(\frac{2}{n}\right)-1)2^{\frac{n-5}{2}}\)
 & \(2^{n-1}+2^{\frac{n-1}{2}}-(\left(\frac{2}{n}\right)+1)\)\\
\(2^{2n-5}+\left(\frac{2}{n}\right)2^{\frac{3n-7}{2}}-2^{n-2}
 -(\left(\frac{2}{n}\right)+1)2^{\frac{n-3}{2}}\)
 & \((2^{n-2}-2^{\frac{n-3}{2}}+\frac{1}{2}(\left(\frac{2}{n}\right)-1))^2\)\\
\(2^{2n-5}+\left(\frac{2}{n}\right)2^{\frac{3n-7}{2}}-2^{n-2}-(\left(\frac{2}{n}\right)-1)2^{\frac{n-3}{2}}\)
 & \((2^{n-2}+2^{\frac{n-3}{2}}-\frac{1}{2}(\left(\frac{2}{n}\right)+1))^2\)\\
\(2^{2n-5}+\left(\frac{2}{n}\right)2^{\frac{3n-7}{2}}
 -2^{n-3}-\left(\frac{2}{n}\right)2^{\frac{n-3}{2}}\)
 & \(2^{2n-3}-3\cdot2^{n-2}
 +\left(\frac{2}{n}\right)2^{\frac{n-1}{2}}\)\\
\(2^{2n-5}+(2\left(\frac{2}{n}\right)+1)2^{\frac{3n-9}{2}}+(\left(\frac{2}{n}\right)-1)2^{n-4}-(\left(\frac{2}{n}\right)+1)2^{\frac{n-5}{2}}\)
 & \(2^{n-1}-2^{\frac{n-1}{2}}+(\left(\frac{2}{n}\right)-1)\)\\
\bottomrule
\end{tabular}
\end{table}
\end{theorem}

\begin{proof} The desired result follows from Theorem \ref{lem:famIV-constituents} by an argument analogous to that used in the proof of Theorem \ref{thm:family-I}, so we omit  the details.
\end{proof}

\begin{example}
\label{ex:famIV-3-3}
Let \(m=3\) and $k=3$. The code
\(\C_{D_{F_1,1},D_{F_2,1}}\) in Theorem~\ref{thm:famIV-zero} is a binary linear code with parameters
\([18225,16,8640]\). Its weight enumerator is $
  1+270z^{8640}+14400z^{9072}+18225z^{9088}
  +32400z^{9144}+240z^{9720}.$
\end{example}
\begin{remark}
It follows from the definition of the Cartesian-product trace code
$\mathcal{C}_{D_1,D_2}$ in \eqref{eq:product-code} that the third construction in
\cite{MesnagerQianCaoYuan2023} coincides with the special case of our construction in which
$D_1=D_2$. In contrast, the two defining sets in each of our constructions
above are distinct (see Remarks \ref{re3.5} and \ref{re3.19}, and Propositions \ref{prop:family-II-images} and \ref{prop:famIV-distinct-sets} ). Hence our
constructions are genuinely different from the third construction in
\cite{MesnagerQianCaoYuan2023}.
%By the definition of the Cartesian-product trace code $\C_{D_1,D_2}$ in \eqref{eq:product-code}, the third construction
%in \cite{MesnagerQianCaoYuan2023} is a special case of our construction with $D_1=D_2$.
%In contrast, the two defining sets in each of our constructions above are
%distinct. We will provide a detailed verification of this point shortly.  Therefore,
%our constructions are genuinely different from that in the third construction in \cite{MesnagerQianCaoYuan2023}.
\end{remark}

%{\color{red}\begin{proposition}
%Assume the same conditions in Theorem \ref{thm:family-I}, we have $D_{F_1,\theta}\neq D_{F_2,1}$.
%\end{proposition}}
\subsection{Minimality}
\label{sec:minimality}
In this subsection, we show that, by Lemma \ref{lem:AB-condition}, all the binary linear codes constructed in Sections \ref{sec:family-I}, \ref{sec:family-II}, \ref{sec:family-iii}, \ref{sec:famIV} are minimal, without imposing any additional conditions. Since the proofs of minimality for these codes are similar and rather lengthy, we only present the proof for the codes in Theorem \ref{thm:family-I-minimality} as a representative example; the minimality of the remaining codes follows by similar arguments.

\begin{theorem}
\label{thm:family-I-minimality}
Let \(m\geq4\) be even and \(n=2m\). Then the codes $\C_{D_{F_2,1}}$ in Theorem \ref{lem:family-I-second-factor} and
\(\C_{D_{F_1,\theta},D_{F_2,1}}\) in
Theorem~\ref{thm:family-I} are minimal.
\end{theorem}
\begin{proof}
From Theorem \ref{lem:family-I-second-factor} and Table \ref{tab:family-I-second-factor}, we have $w_{\min}=2^{n-3}-2^{m-1}$ and $w_{\max}=2^{n-3}+2^{m-1}$. Then substituting these values into the inequality of Lemma \ref{lem:AB-condition}, we obtain $2w_{\min}-w_{\max}=2^{m-1}(2^{m-2}-3)>0$ since \(m\geq4\). Hence, the code $\C_{D_{F_2,1}}$ is minimal. Similarly, we can show that \(\C_{D_{F_1,\theta},D_{F_2,1}}\) in
Theorem~\ref{thm:family-I} is minimal.
\end{proof}

\begin{theorem} Let \(m\geq3\) be an integer and \(n=2m+1\). Then the codes $\C_{D_{F_i,1}}~(i=1,2)$ in Theorem \ref{lem:family-II-factors} and \(\C_{D_{F_1,1},D_{F_2,1}}\) in Theorem \ref{thm:family-II} are minimal.
\end{theorem}

\begin{theorem}
Let \(n=3m\) and \(m\geq3\) be an integer satisfying \(m\not\equiv1\pmod3\). Then the codes $\C_{D_{F_i,1}}~(i=2,3)$ in Theorem \ref{lem:family-iii-second-factors} and \(\C_{D_{F_1,\theta},D_{F_i,1}}\) in Theorem \ref{thm:family-iii} are minimal.
\end{theorem}

\begin{theorem}
Let \(n=km~(k\in \{3,5\})\) and \(m\) be a positive integer with \(m\equiv3\pmod6\). Then the codes $\C_{D_{F_i,1}}~(i=1,2)$ in Theorem \ref{lem:famIV-constituents} and \(\C_{D_{F_1,1},D_{F_2,1}}\) in Theorem \ref{thm:famIV-zero} are minimal.
\end{theorem}

\section{Local Repairability of the Constructed Codes}
\label{sec:lrc}
In this section, we investigate the local repairability of the Cartesian-product trace codes constructed in Section \ref{sec:families}. We first establish local recovery relations and lower bounds on availability. Finally, by puncturing the constructed codes onto suitably chosen coordinate sets and taking the duals of the resulting codes, we obtain explicit trace-code realizations of a family of binary
$[4s,3s-2,4]$ LRCs with all-symbol locality $3$ that attain the
Singleton-like bound.
%Finally, we obtain optimal binary LRCs with all-symbol locality $3$ by puncturing and dualization.
\subsection{Local recovery and availability}
\label{sec:lrc-recovery}
Let \(\C\) be a binary linear code of length \(N\), and let \(r\)
be a positive integer. The code \(\C\) is called a \emph{locally repairable code (LRC) with all-symbol locality \(r\)} if each symbol can be recovered from at most \(r\) other symbols
\cite{HaoXia,HuangYaakobiUchikawaSiegel2016}.
More precisely, for each
\(i\in\{1,\ldots,N\}\), there exists a set
\(R_i\subseteq\{1,\ldots,N\}\setminus\{i\}\) with \(|R_i|\le r\)
such that, for every codeword \(\bc=(c_1,\ldots,c_N)\in\C\), the
symbols \(c_j\), \(j\in R_i\), uniquely determine \(c_i\). Such a
set \(R_i\) is called a \emph{recovery set} for coordinate \(i\).

If coordinate \(i\) admits \(t\) pairwise disjoint recovery sets,
each of size at most \(r\), it has \((r,t)\)-availability
\cite{RawatPapailiopoulosDimakisVishwanath2016}. The code \(\C\) has
all-symbol \((r,t)\)-availability if this property holds for every
coordinate \cite{HuangYaakobiUchikawaSiegel2016}. In distributed storage systems, having \(t\) pairwise disjoint recovery sets provides \(t+1\) independent ways to read a code symbol in parallel \cite{RawatPapailiopoulosDimakisVishwanath2016}, making high availability particularly useful for hot data \cite{HuangYaakobiUchikawaSiegel2016,RawatPapailiopoulosDimakisVishwanath2016}.

We next establish local recovery relations for the code in \eqref{eq:product-code}
and apply these relations to the four families constructed in Section~\ref{sec:families}.

\begin{proposition}
\label{prop:lrc-rectangular-recovery}
Let \(D_1,D_2\subseteq\F_{2^n}^{*}\) with
\(\ell_i=|D_i|\ge2\) for $i\in \{1,2\}$, and  define
\(\C_{D_1,D_2}\) as in \eqref{eq:product-code}. Then every
coordinate of \(\C_{D_1,D_2}\) has locality at most \(3\). Moreover, for each coordinate $(d,e)\in D_1\times D_2$, the sets $
  R(d',e')=\{(d,e'),(d',e),(d',e')\},$ \(d'\in D_1\setminus\{d\}\) and
\(e'\in D_2\setminus\{e\}\), form \((\ell_1-1)(\ell_2-1)\) distinct
recovery sets of size \(3\), among which at least
\(\min\{\ell_1-1,\ell_2-1\}\) can be chosen pairwise disjoint.
\end{proposition}

\begin{proof}
Fix a coordinate \((d,e)\in D_1\times D_2\). For any
\(d'\in D_1\setminus\{d\}\) and
\(e'\in D_2\setminus\{e\}\), every codeword
\(\bc_{a,b}\in\C_{D_1,D_2}\), write
\(c_{(d,e)}=\Tr_n(ad+be)\),  satisfies $
  c_{(d,e)}+c_{(d,e')}+c_{(d',e)}+c_{(d',e')}=0.$
Hence
\[
  c_{(d,e)}=c_{(d,e')}+c_{(d',e)}+c_{(d',e')},
\]
so the symbol $c_{(d,e)}$ can be recovered from the three coordinates in $R(d',e')$. As $d'\neq d$ and $e'\neq e$, these three coordinates are pairwise distinct and none of them equals $(d,e)$, thus $R(d',e')$ is a recovery set of size exactly 3 for \((d,e)\). Since \(\ell_1, \ell_2\ge2\), such $d'$ and $e'$ exist, and then every coordinate has locality at most 3.

Moreover, if \(R(d',e')=R(d'',e'')\), then comparing the unique elements with first coordinate \(d\) and second coordinate \(e\) yields \(e'=e''\) and \(d'=d''\), respectively. Thus distinct choices of \((d',e')\) give distinct recovery
sets, yielding \((\ell_1-1)(\ell_2-1)\) sets of this form.

Put \(t=\min\{\ell_1-1,\ell_2-1\}\). Choose distinct elements
\(d_1,\ldots,d_t\in D_1\setminus\{d\}\) and distinct elements
\(e_1,\ldots,e_t\in D_2\setminus\{e\}\).  Consider the $t$ recovery sets
\[
  R_j=\{(d,e_j),(d_j,e),(d_j,e_j)\},
  \qquad 1\le j\le t.
\]
For \(j \neq k\), the row points satisfy \((d, e_j) \neq (d, e_k)\) since
\(e_j \neq e_k\); the column points satisfy \((d_j, e) \neq (d_k, e)\) since
\(d_j \neq d_k\); and the corner points satisfy \((d_j, e_j) \neq (d_k, e_k)\).
Points of different types cannot coincide either: \((d, e_j) = (d_k, e)\) or
\((d, e_j) = (d_k, e_k)\) would force \(d = d_k\); \((d_j, e) = (d_k, e_k)\)
would force \(e = e_k\); both contradicting the choices of \(d_k\) and \(e_k\); the remaining cross-type comparisons follow by symmetry.
Hence, \(R_1, \ldots, R_t\) are pairwise disjoint, and each $R_j$ excludes \((d, e)\) since $e_j\neq e$ and $d_j\neq d$.

This completes the proof.
\end{proof}
For the four families of binary linear codes constructed in Section \ref{sec:families} (Theorems~\ref{thm:family-I},
\ref{thm:family-II}, \ref{thm:family-iii}, and~\ref{thm:famIV-zero}), the two defining sets are chosen so that the constituent codes have the same length
$\ell=\ell_1=\ell_2$, and the length of the code is $N=\ell^{2}$. Hence
$\min\{\ell_1-1,\ell_2-1\}=\ell-1=\sqrt{N}-1$, and Proposition~\ref{prop:lrc-rectangular-recovery} yields the following corollary.
\begin{corollary}\label{cor:availability}
Under the respective hypotheses of
Theorems~\ref{thm:family-I},
\ref{thm:family-II}, \ref{thm:family-iii}, and~\ref{thm:famIV-zero}, let $\mathcal{C}$ be the corresponding constructed code and
let $\ell$ denote the common length of its two constituent codes, so that
$N=\ell^{2}$ and $\ell\ge 3$. Then $\mathcal{C}$ has all-symbol
$(3,\ell-1)$-availability, equivalently all-symbol $(3,\sqrt{N}-1)$-availability:
every coordinate of $\mathcal{C}$ has locality at most $3$, and admits
% by Proposition~\ref{prop:lrc-rectangular-recovery}, admits
\begin{enumerate}
\item[(i)] $(\ell-1)^{2}$ distinct recovery sets of size $3$, and
\item[(ii)] at least $\ell-1=\sqrt{N}-1$ pairwise disjoint recovery sets of size $3$.
\end{enumerate}
%The corresponding values are given in
%Table~\ref{tab:lrc-availability}.
%\begin{table}[htbp]
%\centering
%\caption{Local recovery guarantees for the four families.}
%\label{tab:lrc-availability}
%\small
%\renewcommand{\arraystretch}{1.2}
%\begin{tabular}{@{}lcc@{}}
%\toprule
%Case & Constituent length \(\ell\) & Disjoint recovery sets\\
%\midrule
%\(n=2m\)
 % & \(2^{2m-2}-1\) & \(2^{2m-2}-2\)\\
%\(n=2m+1\)
 % & \(2^{2m-1}+\left(\frac{2}{n}\right)2^{m-1}-1\)
 % & \(2^{2m-1}+\left(\frac{2}{n}\right)2^{m-1}-2\)\\
%\(n=3m\)
%  & \(2^{3m-2}-1\) & \(2^{3m-2}-2\)\\
%\(n=km, k\in\{3,5\}\)
 % & \(2^{n-2}+\left(\frac{2}{n}\right)2^{(n-3)/2}-1\)
%  & \(2^{n-2}+\left(\frac{2}{n}\right)2^{(n-3)/2}-2\)\\
%\bottomrule
%\end{tabular}
%\end{table}
\end{corollary}

%\begin{corollary}
%\label{cor:lrc-four-families}
%Under the respective hypotheses of Theorems~\ref{thm:family-I},
%\ref{thm:family-II}, \ref{thm:family-iii}, and~\ref{thm:famIV-zero},
%each constructed code has all-symbol \((3,\ell-1)\)-availability,
%where \(\ell\) is the common length of its two constituent codes.
%In particular, every coordinate has locality at most
%\(3\) and admits at least \(\ell-1\) pairwise disjoint recovery sets
%of size \(3\). The corresponding values are given in
%Table~\ref{tab:lrc-availability}.
%\end{corollary}

For example, the code in Example~\ref{ex:family-II-m3} has parameters
\([1225,12,560]\), and its two constituent codes both have length
\(35\). Hence every coordinate admits at least \(35-1=34\) pairwise
disjoint recovery sets of size \(3\). Moreover,
Proposition~\ref{prop:lrc-rectangular-recovery} provides
\((35-1)^2=1156\) distinct rectangular recovery sets of size \(3\)
for each coordinate.

Proposition \ref{prop:lrc-rectangular-recovery} shows that the code \(\C_{D_1,D_2}\) defined by \eqref{eq:product-code} has all-symbol locality at most 3. We next characterize when it has all-symbol locality exactly 2. For a subset \(D\) of \(\F_{2^n}\), write
\(D+D=\{x+y:x,y\in D\}\).

To this end, we first present the following lemma, which will be used to characterize when \(\C_{D_1,D_2}\) has all-symbol locality  2.
\begin{lemma}\label{2} \cite[Claim 1]{HaoXia} A code symbol \(c_i\) of a linear code \(\C\) has locality \(r\) if and only if there exists a codeword in \(\C^\perp\) of Hamming weight at most \(r+1\) whose support contains \(i\).
\end{lemma}
\begin{proposition}
\label{prop:lrc-exact-two}
Let \(D_1,D_2\subseteq\F_{2^n}^{*}\) with \(|D_i|\ge2\), and
define \(\C_{D_1,D_2}\) as in \eqref{eq:product-code}.
Then \(\C_{D_1,D_2}\) has all-symbol locality \(2\) if and only if
$D_i\subseteq D_i+D_i, i\in\{1,2\}.$
\end{proposition}

\begin{proof}
By Lemma~\ref{lem:product-projective}, \(\C_{D_1,D_2}\) is projective, and hence  $d(\mathcal{C}_{D_1,D_2}^\perp)\geq 3$. It therefore follows from Lemma \ref{2} that a coordinate of \(\C_{D_1,D_2}\) has locality exactly 2 if and only if it is contained in the support of  a codeword of weight 3 in $\mathcal{C}_{D_1,D_2}^\perp$.
%Since a coordinate of a linear code has locality $r$ if and only if it is covered by a nonzero codeword in $\mathcal{C}^\perp$ of weight at most $r+1$  \cite{HaoXia}, a coordinate of $\mathcal{C}$ has locality $2$ if and only if it belongs to the support of a weight-$3$ codeword in \(\C^\perp\).

We first prove sufficiency. Assume that $D_i\subseteq D_i+D_i, i\in\{1,2\},$ and fix an arbitrary coordinate \((d,e)\in D_1\times D_2\). By assumption, there exist \(d_1,d_2\in D_1\) and
\(e_1,e_2\in D_2\) such that \(d=d_1+d_2\) and \(e=e_1+e_2\). For every codeword ${\boldsymbol c}_{a,b}\in \C_{D_1,D_2}$ with $a,b\in \F_{2^n}$, we have
\[
  c_{(d,e)}+c_{(d_1,e_1)}+c_{(d_2,e_2)}=0.
\]
Thus, $c_{(d,e)}=c_{(d_1,e_1)}+c_{(d_2,e_2)}$, and then $c_{(d,e)}$ can be recovered from $c_{(d_1,e_1)}$ and $c_{(d_2,e_2)}$. It follows from $0\notin D_i$ that these three coordinates are pairwise distinct. Hence, \(\{(d_1,e_1),(d_2,e_2)\}\) is a recovery set of size exactly 2 for $(d,e)$. Since $(d,e)$ was arbitrary, every coordinate has locality at most 2. Projectivity excludes locality 1, and hence $\C_{D_1,D_2}$ has all-symbol locality exactly 2.

Conversely, assume that \(\C_{D_1,D_2}\) has all-symbol locality 2. Fix an arbitrary $d\in D_1$ and choose any $e\in D_2$. Since the coordinate $(d,e)$ has locality 2, it is contained in the support of  a codeword ${\boldsymbol h}\in \mathcal{C}_{D_1,D_2}^\perp$ of weight 3. Write supp$({\boldsymbol h})=\{(d,e),(d_1,e_1),(d_2,e_2)\},$ where \(d_1,d_2\in D_1\) and
\(e_1,e_2\in D_2\). Since ${\boldsymbol h}$ is orthogonal to every codeword ${\boldsymbol c}_{a,b}\in \C_{D_1,D_2}$, we obtain
\[
  \Tr_n\bigl(a(d+d_1+d_2)+b(e+e_1+e_2)\bigr)=0
  \qquad\text{for all }a,b\in\F_{2^n}.
\]
Taking \(b=0\) gives $\Tr_n\bigl(a(d+d_1+d_2))=0$ for all $a\in \F_{2^n}$. Therefore, we obtain $d=d_1+d_2\in D_1+D_1.$ Since $d\in D_1$ was arbitrary, we conclude that $D_1\subseteq D_1+D_1.$ Similarly, fix an arbitrary $e\in D_2$ and choose any $d\in D_1$. Applying the same argument to the coordinate $(d,e)$, and taking $a=0$ in the trace identity, yields $e=e_1+e_2\in D_2+D_2.$ Hence, $D_2\subseteq D_2+D_2$.

This completes the proof.
%and then \(a=0\), the nondegeneracy of the trace
%pairing yields \(d=d_1+d_2\) and \(e=e_1+e_2\).
%Since both defining sets are nonempty, every coordinate has locality
%\(2\) precisely when both stated inclusions hold.
\end{proof}

\begin{corollary}
\label{cor:lrc-positive-sign}
Under the hypotheses of Theorem~\ref{thm:family-II} or
Theorem~\ref{thm:famIV-zero}, suppose additionally that \( \left(\frac{2}{n}\right)=1\). Then the code constructed in the corresponding theorem has all-symbol locality \(2\).
\end{corollary}
\begin{proof}
Fix $i\in\{1,2\}$. By the constructions in Theorems \ref{lem:family-II-factors} and \ref{lem:famIV-constituents},
the defining set $D_i=D_{F_i,1}$ is contained in $H_1$, where
$H_1$ is an additive subgroup of order $|H_1|=2^{n-1}$.
Under the additional assumption $\left(\frac{2}{n}\right)=1$,
the cardinality formulas in these two theorems yield
$$
|D_i|-\frac{|H_1|}{2}
=
\begin{cases}
2^{m-1}-1, & \text{in Theorem \ref{thm:family-II}},\\[1mm]
2^{(n-3)/2}-1, & \text{in Theorem \ref{thm:famIV-zero}}.
\end{cases}
$$
This quantity is strictly positive in both cases, since $m\geq 3$
in Theorem \ref{thm:family-II} and $n\geq 9$ in Theorem \ref{thm:famIV-zero}. Hence,
\begin{equation}\label{eq:large-defining-set}
2|D_i|-|H_1|>0.
\end{equation}

We now show that $D_i\subseteq D_i+D_i$. Let $d\in D_i$ be
arbitrary. Since $D_i\subseteq H_1$ and $H_1$ is an additive
subgroup, both $D_i$ and its translate $d+D_i$ are subsets of
$H_1$. Moreover, $|d+D_i|=|D_i|$. Applying the
inclusion--exclusion principle and using
$|D_i\cup(d+D_i)|\leq |H_1|$, we obtain
$$
\begin{aligned}
|D_i\cap(d+D_i)|
&=|D_i|+|d+D_i|-|D_i\cup(d+D_i)|\\
&\geq 2|D_i|-|H_1|>0,
\end{aligned}
$$
where the last inequality follows from
\eqref{eq:large-defining-set}. Thus, there exists an element $
x\in D_i\cap(d+D_i).$

Consequently, $x\in D_i$, and there exists $y\in D_i$ such that
$x=d+y$. Hence, $
d=x+y\in D_i+D_i.
$
As $d\in D_i$ was arbitrary, we conclude that $
D_i\subseteq D_i+D_i.$ This holds for both $i=1$ and $i=2$. Therefore, the constructed code has all-symbol locality $2$ by Proposition \ref{prop:lrc-exact-two}.
\end{proof}
We next give a concrete example demonstrating both the locality and the availability of the constructed code.
\begin{example}
\label{ex:lrc-1225}
Consider the \([1225,12,560]\) code \(\C_{D_1,D_2}\) in
Example~\ref{ex:family-II-m3}, where \(m=3\), \(n=7\), and
\(D_i=D_{F_i,1}\) (\(i=1,2\)) are defined in \eqref{eq:family-II-functions}
and \eqref{eq:family-II-sets}. Represent \(\F_{2^7}=\F_2(\alpha)\) with
\(\alpha^7+\alpha+1=0\). Then \(|D_1|=|D_2|=35\) and
\(D_1,D_2\subseteq H_1\setminus\{0\}\), where
\(H_1=\{z\in\F_{2^7}:\Tr_7(z)=0\}\). For
\(a,b\in\F_{2^7}\), the corresponding codeword is
\[
  \bc_{a,b}=\bigl(c_{(d,e)}\bigr)_{(d,e)\in D_1\times D_2},
  \qquad c_{(d,e)}=\Tr_7(ad+be).
\]

By exhaustive computation in \(\mathbb F_{2^7}\), we have $
  |D_i\cap(z+D_i)|=18~\text{for every }z\in D_i, i\in\{1,2\}.$
For any \((d,e)\in D_1\times D_2\), put
\[
  S(d,e)=\bigl(D_1\cap(d+D_1)\bigr)\times\bigl(D_2\cap(e+D_2)\bigr),
\]
so that \(|S(d,e)|=18^2=324\). Since \(0\notin D_1\cup D_2\), each
\((x,y)\in S(d,e)\) determines two distinct coordinates
\((x,y),(d+x,e+y)\in(D_1\times D_2)\setminus\{(d,e)\}\) satisfying
\[
  c_{(x,y)}+c_{(d+x,e+y)}
  =\Tr_7(ax+by)+\Tr_7\bigl(a(d+x)+b(e+y)\bigr)
  =\Tr_7(ad+be)=c_{(d,e)}.
\]
Thus \(R_{x,y}(d,e)=\{(x,y),(d+x,e+y)\}\) is a recovery set of size \(2\)
for \((d,e)\). Since \((x,y)\ne(d+x,e+y)\) and \(\bigl(d+(d+x),\,e+(e+y)\bigr)=(x,y)\)
for all \((x,y)\in S(d,e)\), two sets \(R_{x,y}(d,e)\) and
\(R_{x',y'}(d,e)\) coincide if \((x',y')\in\bigl\{(x,y),\,(d+x,e+y)\bigr\}\)
and are disjoint otherwise. Hence \(S(d,e)\) is partitioned into
\[
  \frac{|S(d,e)|}{2}=\frac{18^2}{2}=162
\]
pairwise disjoint recovery sets of size \(2\). By
Proposition~\ref{prop:lrc-exact-two}, every recovery set of size \(2\) for
\((d,e)\) is of this form. Consequently, \(\C_{D_1,D_2}\) has
all-symbol locality \(2\) and all-symbol \((2,162)\)-availability.

To give an explicit instance of these disjoint recovery sets, note that
\(\Tr_7(\alpha^i)=0\) for \(1\le i\le6\) and \(\Tr_7(\alpha^7)=1\).
Since \(\alpha^3,\alpha^9=\alpha^3+\alpha^2\in H_1\), Proposition~\ref{prop:family-II-images}
implies that \(\alpha\in D_1\cap D_2\), and by Frobenius invariance the
entire orbit
\[
  \{\alpha,\,\alpha^2,\,\alpha^4,\,\alpha^8=\alpha+\alpha^2,\,
    \alpha^{16}=\alpha^2+\alpha^4,\,\alpha^{32}=\alpha+\alpha^2+\alpha^4,\,
    \alpha^{64}=\alpha+\alpha^4\}
\]
lies in \(D_1\cap D_2\). Fix the coordinate
\(P_0=(\alpha,\alpha)\). Direct calculation gives
%Using the decompositions \(\alpha=\alpha^2+(\alpha+\alpha^2)=\alpha^4+(\alpha+\alpha^4)\),
%different choices of
\((x,y)\in\{\alpha^2,\alpha+\alpha^2,\alpha^4\}^2\subseteq S(\alpha,\alpha)\), for example, the following four pairwise disjoint recovery sets of
size \(2\) for \(P_0\):
\[
  \begin{aligned}
    R_1 &=\bigl\{(\alpha^2,\alpha^2),\,(\alpha+\alpha^2,\alpha+\alpha^2)\bigr\},
    &\qquad
    R_2 &=\bigl\{(\alpha^2,\alpha+\alpha^2),\,(\alpha+\alpha^2,\alpha^2)\bigr\},\\
    R_3 &=\bigl\{(\alpha^2,\alpha^4),\,(\alpha+\alpha^2,\alpha+\alpha^4)\bigr\},
    &\qquad
    R_4 &=\bigl\{(\alpha^4,\alpha^4),\,(\alpha+\alpha^4,\alpha+\alpha^4)\bigr\}.
  \end{aligned}
\]
For each \(R_k=\{Q_k,Q_k'\}\) (\(1\le k\le4\)), every codeword satisfies
\(c_{P_0}=c_{Q_k}+c_{Q_k'}\). For instance, taking \(a=\alpha^6\) and
\(b=\alpha^5\) gives
\(c_{P_0}=\Tr_7(\alpha^7+\alpha^6)=1\), while the symbol pairs on
\(R_1,R_2,R_3,R_4\) are
\[
  (c_{Q_1},c_{Q_1'})=(1,0),\quad
  (c_{Q_2},c_{Q_2'})=(1,0),\quad
  (c_{Q_3},c_{Q_3'})=(0,1),\quad
  (c_{Q_4},c_{Q_4'})=(0,1),
\]
each summing to \(1=c_{P_0}\) in \(\F_2\).
\end{example}

\subsection{Optimal locally repairable codes}
\label{sec:lrc-punctured-duals}
In Subsection \ref{sec:lrc-recovery}, we investigated the local repairability of
$\mathcal{C}_{D_1,D_2}$ itself. We now show that the duals of
suitably punctured versions of these codes yield optimal binary LRCs
with all-symbol locality $3$. The coordinate sets are chosen so that
$E$ consists of $\mathbb{F}_2$-linearly independent elements and
$F$ is a two-dimensional affine subspace over $\mathbb{F}_2$.
These choices allow us to determine the parameters and minimum
distances explicitly. In particular, we obtain an explicit trace-code
realization of the $[4s,3s-2,4]$ binary LRC family with all-symbol
locality $3$ classified by Hao et al. \cite{HaoXia}.

For $E\subseteq D_1$ and $F\subseteq D_2$, let
$\mathcal{C}_{E,F}$ denote the code obtained from
$\mathcal{C}_{D_1,D_2}$ in (2.5) by retaining only the coordinates
indexed by $E\times F$. Recall that for a binary linear \([N,K,d]\) LRC with all-symbol locality \(r\), the minimum distance satisfies the Singleton-like bound~(see
\cite[Eq.~(2)]{GopalanHuangSimitciYekhanin2012},
\cite[Proposition~2]{HaoXia})
\begin{equation}\label{eq:singleton-lrc}
  d \le N - K - \left\lceil \frac{K}{r} \right\rceil + 2.
\end{equation}
The following proposition determines the parameters of
$\mathcal{C}_{E,F}$ and its dual, and shows that the dual code
attains the Singleton-like bound with equality.

\begin{proposition}
\label{prop:lrc-puncture-dual}
Let \(D_1,D_2\subseteq\F_{2^n}^{*}\). Suppose that
\(E=\{d_1,\ldots,d_s\}\subseteq D_1\) consists of \(s\ge2\) linearly independent elements over \(\F_2\), and
\(F=p+\operatorname{span}_{\F_2}\{u,v\}\subseteq D_2\) with \(p\in D_2\) and \(u,v\in\mathbb F_{2^n}\) linearly independent over \(\mathbb F_2\). Then
\(\C_{E,F}\) is a binary \([4s,s+2,4]\) code, and its dual
\(\C_{E,F}^\perp\) is a binary \([4s,3s-2,4]\) LRC with
all-symbol locality \(3\) attaining  the Singleton-like bound \eqref{eq:singleton-lrc}.
\end{proposition}

\begin{proof} For \(1\le i\le s\), order the \(i\)-th block of \(E\times F\)  as
\((d_i,p),(d_i,p+u),(d_i,p+v),(d_i,p+u+v)\). For \(a,b\in\mathbb{F}_{2^n}\) and \(x,y\in\mathbb{F}_2\),
the corresponding coordinate of the codeword \(\boldsymbol{c}_{a,b}\in\mathcal{C}_{E,F}\) satisfies
\[
  (\boldsymbol{c}_{a,b})_{(d_i,p+xu+yv)}
  = \operatorname{Tr}_n\bigl(ad_i+b(p+xu+yv)\bigr)
  = \lambda_i+\beta x+\gamma y,
\]
where \(\lambda_i=\Tr_n(ad_i+bp)\), \(\beta=\Tr_n(bu)\), and
\(\gamma=\Tr_n(bv)\). Since \(u,v\) are linearly independent over \(\F_2\),
\((\beta,\gamma)\) takes all values in \(\F_2^2\) as \(b\) varies over
\(\F_{2^n}\). Similarly, for any fixed \(b\), since \(d_1,\ldots,d_s\) are linearly
independent over \(\F_2\), \((\lambda_1,\ldots,\lambda_s)\)
takes all values in \(\F_2^s\) as \(a\) varies over \(\F_{2^n}\).
Hence, \((\lambda_1,\ldots,\lambda_s,\beta,\gamma)\) ranges
over all of \(\F_2^{s+2}\), so \(\dim\C_{E,F}=s+2\). A generator matrix of $\mathcal{C}_{E,F}$ is therefore
\begin{equation}
  H_s=
  \begin{pmatrix}
    I_s\otimes(1\ 1\ 1\ 1)\\
    \mathbf{1}_s\otimes(0\ 1\ 0\ 1)\\
    \mathbf{1}_s\otimes(0\ 0\ 1\ 1)
  \end{pmatrix},
  \label{eq:lrc-puncture-check}
\end{equation}
where \(I_s\) is the \(s\times s\) identity matrix and \(\mathbf{1}_s\)
is the all-one row vector of length \(s\).

Hence, \(H_s\) is a parity-check matrix of \(\C_{E,F}^\perp\), and
\(\dim\C_{E,F}^\perp=4s-(s+2)=3s-2\).

We next determine $d(\mathcal{C}_{E,F})$. Consider a nonzero
codeword with parameters
$(\lambda_1,\ldots,\lambda_s,\beta,\gamma)$. If
$(\beta,\gamma)=(0,0)$, then at least one $\lambda_i$ is nonzero,
and every such nonzero $\lambda_i$ contributes a block of weight
$4$. If $(\beta,\gamma)\neq(0,0)$, then
$\lambda_i+\beta x+\gamma y$ is a nonconstant affine function on
$\mathbb{F}_2^2$ for every $i$. It therefore takes each of the
values $0$ and $1$ exactly twice, so every block has weight $2$,
and the total weight is $2s\geq4$. Thus every nonzero codeword has
weight at least $4$. Equality is attained by choosing
$
(\lambda_1,\ldots,\lambda_s,\beta,\gamma)
=(1,0,\ldots,0,0,0),
$
which produces a single block $(1,1,1,1)$ and zeros elsewhere.
Hence,
$
d(\mathcal{C}_{E,F})=4.
$

We now consider the dual code. Every column of $H_s$ is nonzero,
and any two distinct columns are linearly independent. Consequently,
$
d(\mathcal{C}_{E,F}^{\perp})\geq3.
$
Moreover, the sum of the first $s$ rows of $H_s$ is the all-one
vector $\mathbf{1}_{4s}$. Thus $\mathbf{1}_{4s}\in\mathcal{C}_{E,F}$,
which implies that every codeword of $\mathcal{C}_{E,F}^{\perp}$
has even weight. On the other hand, the four columns corresponding to
any block sum to zero, so the support of that block gives a dual
codeword of weight $4$. It follows that
$$
d(\mathcal{C}_{E,F}^{\perp})=4.
$$

For each $1\leq i\leq s$, the row of $H_s$ supported on the
$i$-th block yields the parity-check equation
$$
c_{(d_i,p)}+c_{(d_i,p+u)}+c_{(d_i,p+v)}+c_{(d_i,p+u+v)}=0
$$
for every $\boldsymbol{c}\in\mathcal{C}_{E,F}^{\perp}$. Hence,
every symbol in a block can be recovered from the other three symbols
in the same block. Since these blocks cover all $4s$ coordinates,
$\mathcal{C}_{E,F}^{\perp}$ has all-symbol locality $3$.

Finally, for $\mathcal{C}_{E,F}^{\perp}$, we have $N=4s$,
$K=3s-2$, and $r=3$. Since
$
\left\lceil\frac{K}{r}\right\rceil
=\left\lceil\frac{3s-2}{3}\right\rceil=s,
$
the Singleton-like bound becomes
$$
N-K-\left\lceil\frac{K}{r}\right\rceil+2
=4s-(3s-2)-s+2=4.
$$
Because $d(\mathcal{C}_{E,F}^{\perp})=4$, the dual code attains the
bound with equality. This completes the proof.
\end{proof}

\begin{remark}
\label{rem:lrc-hao-comparison}
For \(s=2\), \(\C_{E,F}^\perp\) is the binary \([8,4,4]\) extended
Hamming code. For \(s\ge3\), \(H_s\) in \eqref{eq:lrc-puncture-check} agrees with the
parity-check matrix of the Singleton-optimal \([4s,3s-2,4]\) binary
LRC family classified by Hao et al.~\cite{HaoXia}, up to the
order of its last two rows.
\end{remark}

\begin{corollary}
\label{cor:lrc-puncture-four-families}
Let \(\C_{D_1,D_2}\) be a binary linear code constructed in
Theorem~\ref{thm:family-I}, \ref{thm:family-II}, \ref{thm:family-iii},
or~\ref{thm:famIV-zero}, with defining sets \(D_1,D_2\subseteq\F_{2^n}^*\).
For every \(2\le s\le n-1\), the code \(\C_{D_1,D_2}\) admits a punctured code of
length \(4s\) whose dual is a \([4s,3s-2,4]\) LRC with all-symbol
locality \(3\) attaining  the Singleton-like bound \eqref{eq:singleton-lrc}.
\end{corollary}

\begin{proof}
For any $D\subseteq\mathbb{F}_{2^n}^*$, it follows from \eqref{eq:kernel-D} that
$
K_D=(\operatorname{span}_{\mathbb{F}_2}D)^{\perp},
\dim\mathcal{C}_D
=n-\dim K_D
=\dim\operatorname{span}_{\mathbb{F}_2}D.
$
We distinguish the following two cases.

\medskip
\noindent
\textbf{Case 1: Theorems \ref{thm:family-I} and~\ref{thm:family-iii}.}
In these constructions, $D_1=V\setminus\{0\}$ for an
$(n-2)$-dimensional $\mathbb{F}_2$-subspace $V$, and Theorems
\ref{lem:family-I-second-factor}
and~\ref{lem:family-iii-second-factors} give
$
\dim\operatorname{span}_{\mathbb{F}_2}D_2=n-1.
$
Since $n-2\geq3$, we can choose three $\mathbb{F}_2$-linearly
independent elements $p,u,v\in V$. Define
$$
F=p+\operatorname{span}_{\mathbb{F}_2}\{u,v\}
=\{p,p+u,p+v,p+u+v\}.
$$
All four elements of $F$ are nonzero because $p,u,v$ are linearly
independent, and they all belong to $V$. Hence,
$
F\subseteq V\setminus\{0\}=D_1,
$
and $F$ is a two-dimensional affine subspace over $\mathbb{F}_2$.
Moreover, since $s\leq n-1$ and $D_2$ spans an
$(n-1)$-dimensional space, we can choose a subset
$E\subseteq D_2$ consisting of $s$ linearly independent elements.

The coordinate permutation $(x,y)\mapsto(y,x)$ shows that
$\mathcal{C}_{F,E}$ and $\mathcal{C}_{E,F}$ are permutation
equivalent. Indeed,
$
\operatorname{Tr}_n(ax+by)=\operatorname{Tr}_n(by+ax).
$
The same permutation equivalence holds for their dual codes.
Applying Proposition~\ref{prop:lrc-puncture-dual} to
$\mathcal{C}_{E,F}$, we conclude that
$\mathcal{C}_{F,E}^{\perp}$ is a binary $[4s,3s-2,4]$ LRC with
all-symbol locality $3$ attaining \eqref{eq:singleton-lrc}.

\medskip
\noindent
\textbf{Case 2: Theorems \ref{thm:family-II} and~\ref{thm:famIV-zero}.}
By Theorems \ref{lem:family-II-factors} and~\ref{lem:famIV-constituents}, we have
$
\operatorname{span}_{\mathbb{F}_2}D_i=H_1 (i=1,2),
$
where $\dim H_1=n-1$. Thus, we can choose a subset
$E\subseteq D_1$ consisting of $s$ linearly independent elements.
It remains to find a two-dimensional affine subspace contained in
$D_2$.

Recall that $n\geq7$ and
$
|D_2|
=2^{n-2}+\left(\frac{2}{n}\right)2^{(n-3)/2}-1
\geq2^{n-3}.
$ Since
$D_2\subseteq H_1\setminus\{0\}$, the sum of the two elements in
any unordered pair $\{x,y\}\subseteq D_2$ belongs to
$H_1\setminus\{0\}$. Moreover,
$$
\binom{|D_2|}{2}
\geq\binom{2^{n-3}}{2}
>2^{n-1}-1
=|H_1\setminus\{0\}|,
$$
where the strict inequality holds for every $n\geq7$. Hence, there exist two distinct unordered pairs
$\{a,b\}$ and $\{c,d\}$ in $D_2$ such that
$
a+b=c+d\in H_1\setminus\{0\}.
$
Using \(a+b=c+d\) and \(\{a,b\}\ne\{c,d\}\), we have
\(\{a,b\}\cap\{c,d\}=\emptyset\).
Thus
\[
  F=\{a,b,c,d\}
   =a+\operatorname{span}_{\F_2}\{a+b,a+c\}
   \subseteq D_2.
\]
Applying Proposition~\ref{prop:lrc-puncture-dual} to \(\C_{E,F}\)
shows that its dual is a binary
$[4s,3s-2,4]$ LRC with all-symbol locality $3$ attaining \eqref{eq:singleton-lrc}.

Thus, in Case 1, $\mathcal{C}_{F,E}$ is a punctured code of
$\mathcal{C}_{D_1,D_2}$ of length $4s$ whose dual has the stated
properties; in Case 2, the same holds for $\mathcal{C}_{E,F}$.
This completes the proof.
\end{proof}

To illustrate Corollary \ref{cor:lrc-puncture-four-families}, we next give an explicit punctured code whose dual is an optimal LRC with all-symbol locality $3$.

\begin{example}
\label{ex:lrc-puncture-family-II}
Consider the \([1225,12,560]\) code \(\C_{D_1,D_2}\) from
Example~\ref{ex:family-II-m3} over \(\F_{2^7}=\F_2(\alpha)\) with
\(\alpha^7+\alpha+1=0\). As shown in Example~\ref{ex:lrc-1225},
\(U\setminus\{0\}\subseteq D_1\cap D_2\) for
\(U=\operatorname{span}_{\F_2}\{\alpha,\alpha^2,\alpha^4\}\).
Since \(\alpha,\alpha^2,\alpha^4\) are \(\F_2\)-linearly independent, we
may take \(s=3\) with
\[
  E=\{\alpha,\alpha^2,\alpha^4\}, \qquad
  F=\alpha+\operatorname{span}_{\F_2}\{\alpha^2,\alpha^4\}
   =\{\alpha,\alpha+\alpha^2,\alpha+\alpha^4,\alpha+\alpha^2+\alpha^4\}.
\]
The independence of $\alpha,\alpha^2,\alpha^4$ also implies that
every element of $F$ is nonzero. Consequently,
$E\subseteq D_1$ and $F\subseteq D_2$, and $F$ is a
two-dimensional affine subspace over $\mathbb{F}_2$.

Retaining only the coordinates indexed by $E\times F$ gives a
punctured code $\mathcal{C}_{E,F}$ of $\mathcal{C}_{D_1,D_2}$.
By Proposition \ref{prop:lrc-puncture-dual},
$
\mathcal{C}_{E,F}\text{ is a }[12,5,4]\text{ code},
$
and its dual $\mathcal{C}_{E,F}^{\perp}$ is a $[12,7,4]$ LRC
with all-symbol locality $3$. With the \(12\) coordinates of \(E\times F\) ordered lexicographically
according to the listed order of \(E\) and \(F\), a parity-check matrix
of \(\C_{E,F}^{\perp}\) is
\[
  H_3=
  \left(\begin{array}{*{12}{c}}
    1&1&1&1&0&0&0&0&0&0&0&0\\
    0&0&0&0&1&1&1&1&0&0&0&0\\
    0&0&0&0&0&0&0&0&1&1&1&1\\
    0&1&0&1&0&1&0&1&0&1&0&1\\
    0&0&1&1&0&0&1&1&0&0&1&1
  \end{array}\right).
\]
Three disjoint local repair groups for
$\mathcal{C}_{E,F}^{\perp}$ are \(\{1,2,3,4\}\), \(\{5,6,7,8\}\), and
\(\{9,10,11,12\}\). Accordingly, every codeword
\(\boldsymbol{z}=(z_1,\ldots,z_{12})\in\C_{E,F}^\perp\) satisfies
\[
  z_1+z_2+z_3+z_4=0,\qquad
  z_5+z_6+z_7+z_8=0,\qquad
  z_9+z_{10}+z_{11}+z_{12}=0,
\]
so each symbol is recovered as the sum of the other three symbols in its
group. By
Proposition~\ref{prop:lrc-puncture-dual}, $\mathcal{C}_{E,F}^{\perp}$ has minimum distance $4$ and
attains the Singleton-like bound \eqref{eq:singleton-lrc}, since
\(12-7-\lceil 7/3\rceil+2=4\).
Hence, $\mathcal{C}_{E,F}^{\perp}$ is an optimal
$[12,7,4]$ LRC with all-symbol locality $3$.
\end{example}

\section{Conclusion}
\label{sec:conclusion}
This paper investigated binary linear codes with few weights constructed from two-to-one functions. First, using the construction (\ref{eq:defining-set-code}), we proposed six families of such codes by selecting defining sets associated with two-to-one functions and explicitly determined their weight distributions. Building on these constituent codes, we then constructed four families of binary linear codes with few nonzero weights from Cartesian-product of two distinct trace-restricted defining sets associated with known two-to-one functions. All the constructed codes were shown to be projective, and their minimality was established under the respective parameter assumptions via the Ashikhmin--Barg condition.

We further analyzed the local recovery properties of these codes by exploiting their Cartesian-product coordinate structure.
 Every
constructed code of length $N$ has all-symbol locality at most $3$
and all-symbol $(3,\sqrt{N}-1)$-availability. For the codes in Theorems~\ref{thm:family-II} and~\ref{thm:famIV-zero}, we established all-symbol locality $2$ under
the additional condition $\left(\frac{2}{n}\right)=1$. In particular,
the $[1225,12,560]$ code was shown to have all-symbol locality $2$
and all-symbol $(2,162)$-availability, with explicit pairwise disjoint
recovery sets. Furthermore, for every $2\leq s\leq n-1$, suitable
punctured codes of length $4s$ were obtained whose duals are binary
$[4s,3s-2,4]$ LRCs with all-symbol locality $3$ attaining the
Singleton-like bound. These dual codes provide explicit trace-code
realizations of the optimal LRC family classified by Hao et al. \cite{HaoXia}.

Overall, our results show that Cartesian-product of trace-restricted
defining sets provide a unified framework for constructing projective
minimal few-weight codes and for deriving explicit locality and
availability properties. Future research may focus on determining the exact availability of more families of codes and extending our framework to defining sets constructed from other functions.

\end{document}